**AOS-0002**

# The Agent Operating System (AOS):<br>Layer Definitions and Control Plane Specification

***A Normative Boundary and Governance Contract for Distributed Agentic Systems***

**Ankur Sharma**

*Lead Author, AOS Specification Series*

**Deep Shah**

*Co-Author, AOS Specification Series*

August 2026

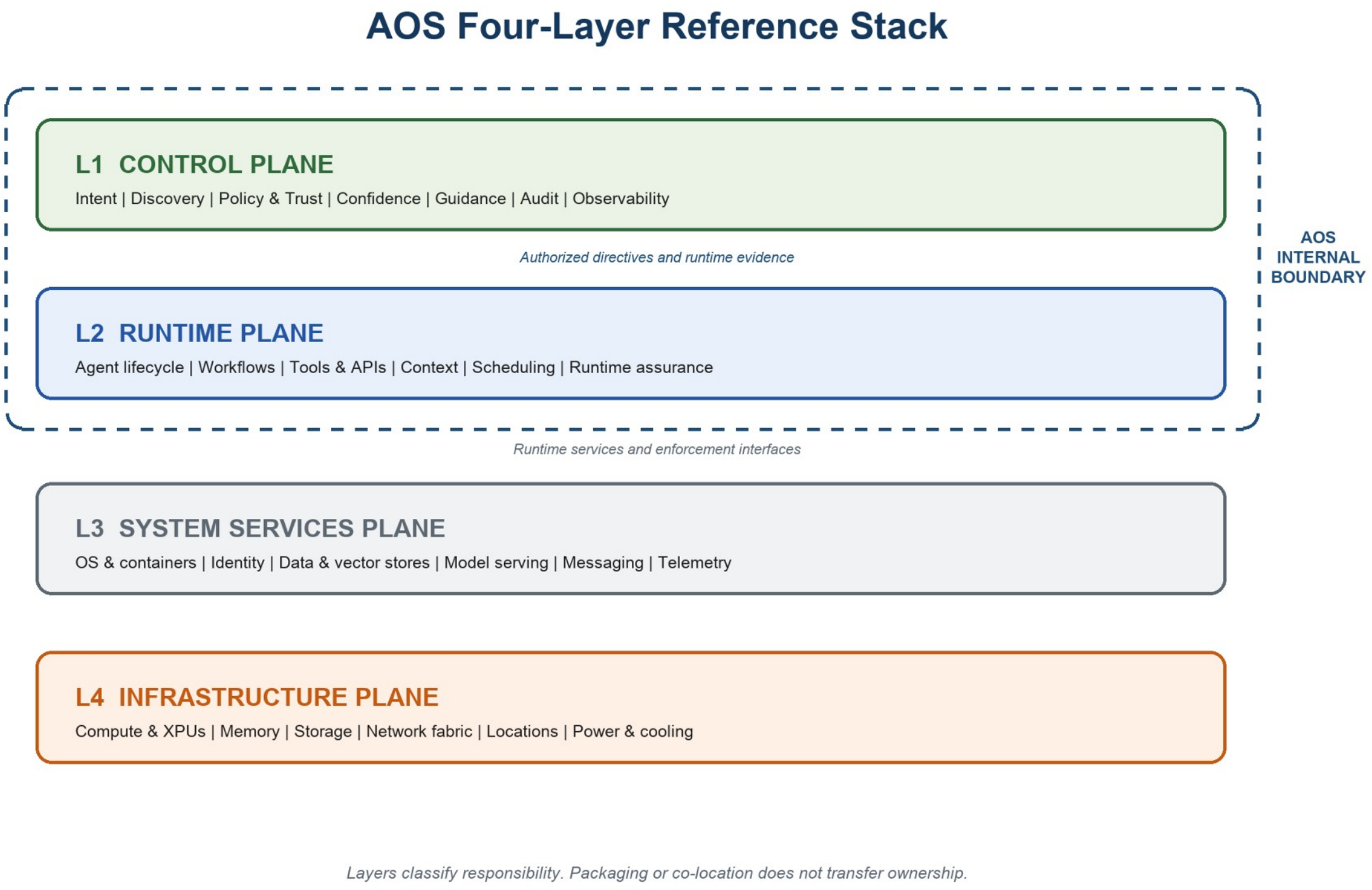

*Figure 1. The AOS four-layer reference stack. Layers 1 and 2 are internal AOS planes; Layers 3 and 4 are external dependency planes consumed through explicit interfaces.*

# Document Control and Editorial Model

*Table 1. Document control and editorial metadata.*

| Field | Value |
| --- | --- |
| **Specification identifier** | AOS-0002 |
| **Document type** | Normative architecture and control-plane technical specification |
| **Authors** | Ankur Sharma (Lead Author), Deep Shah (Co-Author) |
| **Relationship to AOS-0001** | Refines the AOS-0001 constitutional architecture into a four-layer responsibility model while preserving the internal AOS boundary around Layers 1 and 2. |
| **Relationship to aos-core** | aos-core is an evolving reference implementation. It validates selected architectural concepts but does not define the architecture. |
| **Contribution model** | Review comments are acknowledged. Adopted text, figures, algorithms, or implementation artifacts are credited. Co-authorship requires substantial intellectual contribution. |
| **Submission target** | arXiv preprint; subsequent IEEE, ACM, OCP, or community specification review may follow. |

## Normative and Research Language

The terms MUST, MUST NOT, REQUIRED, SHALL, SHALL NOT, SHOULD, SHOULD NOT, RECOMMENDED, MAY, and OPTIONAL are used according to BCP 14 when they appear in uppercase. Normative statements define architectural invariants, layer responsibilities, interface behavior, failure behavior, and conformance.

## Editorial Position

- Responsibility precedes packaging: co-location or bundling does not transfer architectural ownership.
- The four-layer stack does not enlarge the AOS boundary beyond Layers 1 and 2.
- Control and execution remain separable even when implemented in one process.
- Implementations may be plural; conformance depends on declared contracts and observable behavior.

# Contents

# 1. Abstract

The Agent Operating System (AOS) reference architecture requires stable boundaries between semantic control, runtime execution, system services, and infrastructure. Without those boundaries, agent frameworks are described as operating systems, workflow engines are confused with control planes, infrastructure schedulers are treated as agent runtimes, and governance is added as an after-the-fact filter rather than an operating responsibility. This specification defines a four-layer reference stack for distributed agentic systems: Layer 1, the Control Plane; Layer 2, the Runtime Plane; Layer 3, the System Services Plane; and Layer 4, the Infrastructure Plane. It preserves the AOS-0001 constitutional boundary: Layers 1 and 2 are internal AOS planes, while Layers 3 and 4 are external dependency planes that AOS consumes through explicit interfaces. The specification then defines the complete functional contract of Layer 1, including Intent Management, Capability Discovery, Policy and Trust Governance, Confidence Management, Orchestration Guidance, Auditability, and Observability. For each function it specifies inputs, outputs, data ownership, lifecycle, failure handling, and interaction with runtime execution. The Control Plane governs and coordinates; it does not execute workflows, host inference, manage processes, or own infrastructure. The resulting definitions provide shared terminology, a classification method for existing technologies, and conformance criteria for implementations that claim AOS compatibility.

# 2. Executive Summary

Distributed agentic systems combine probabilistic decision-making with deterministic external effects. A user objective may be interpreted by a model, decomposed into several tasks, delegated to remote agents, enriched through retrieval, and completed through APIs that change financial, operational, or physical state. This execution crosses identity, policy, data, protocol, runtime, operating-system, and infrastructure boundaries. A useful operating architecture must state which layer owns each decision and which layer merely supplies an implementation mechanism.

AOS-0002 defines four layers by responsibility rather than by product category or deployment location:

- Layer 1, the Control Plane, decides what work is admissible, under whose authority, with which capabilities, constraints, obligations, confidence actions, and evidence requirements.
- Layer 2, the Runtime Plane, realizes authorized directives by coordinating agents, workflows, tools, models, context, scheduling, routing, retries, and runtime assurance.
- Layer 3, the System Services Plane, supplies shared execution and platform services such as operating-system primitives, containers, identity, messaging, databases, model serving, storage services, service networking, and telemetry backends.
- Layer 4, the Infrastructure Plane, supplies physical or virtual resource capacity: compute, accelerators, memory, storage media, network fabric, locations, power, cooling, and hardware roots of trust.

Layer numbers do not imply that AOS owns all four layers. The AOS architectural boundary encloses Layers 1 and 2. Layers 3 and 4 remain external but indispensable. An AOS implementation may package adapters, agents, or local development dependencies for convenience; packaging does not transfer architectural ownership. A bundled vector database remains a Layer 3 service. A bundled container runtime remains a Layer 3 substrate. A GPU remains Layer 4.

The decisive boundary between Layer 1 and Layer 2 is authorization versus realization. Layer 1 may normalize an objective, identify eligible capabilities, evaluate policy and trust, create orchestration guidance, and issue an AuthorizedExecutionDirective. It MUST NOT itself execute the workflow, invoke a consequential tool as the executor of record, schedule runtime workers, host model inference as a core function, or claim successful completion. Layer 2 accepts the directive, coordinates the work, enforces attached obligations at execution boundaries, and returns results and evidence. Layer 1 then evaluates feedback and may continue, revise, suspend, escalate, or terminate the operating loop.

The Control Plane is defined as seven cooperating functions:

1. Intent Management preserves the original objective and produces a structured, versioned interpretation with constraints, authority references, success criteria, and ambiguity.
2. Capability Discovery resolves required outcomes against a registry of agents, tools, APIs, workflows, models, data services, humans, and execution endpoints.
3. Policy and Trust Governance evaluates deterministic rules, authority, consent, delegation, provider evidence, and obligations before selection and execution.
4. Confidence Management converts multidimensional evidence into bounded control actions such as proceed, retry, fallback, request approval, or terminate.
5. Orchestration Guidance produces plans, candidate bindings, checkpoints, and recovery guidance without becoming the workflow executor.

6. Auditability creates durable semantic evidence that explains who decided what, under which versions and authority, and with which outcome.
7. Observability defines and correlates telemetry needed to operate the distributed system in real time.

Auditability and observability are related but not interchangeable. An observability trace may be sampled, aggregated, or deleted according to operational policy. An audit record for a high-impact decision may require completeness, retention, integrity protection, and legal custody. Implementations may share collection infrastructure, but they MUST preserve the semantic and retention distinction.

This document also resolves common ecosystem ambiguity. An agent framework is principally a Layer 2 programming abstraction. A workflow engine is a Layer 2 execution and state-coordination mechanism. An agent runtime is a Layer 2 realization environment. Kubernetes, Linux, Windows, databases, vector stores, model servers, and identity providers are principally Layer 3 services over Layer 4 resources. A product qualifies as an AOS Control Plane only when it implements the Layer 1 responsibility contract and interoperates with runtime systems through explicit, evidence-bearing directives.

# 3. Scope and Normative Framework

## 3.1 Purpose

This specification has two inseparable purposes. First, it defines the responsibilities, exclusions, state ownership, security concerns, reliability concerns, and interaction contracts of the four-layer AOS reference stack. Second, it supplies the normative functional specification for Layer 1. Combining these subjects prevents the Control Plane from being defined independently of the boundaries that give its functions meaning.

The intended audience includes architecture reviewers, open-source maintainers, platform engineers, runtime developers, protocol designers, policy and assurance teams, infrastructure providers, and organizations evaluating products that claim to be an AI or agent operating system.

## 3.2 Relationship to AOS-0001

AOS-0001 defines the constitutional operating architecture and places the Control and Governance Plane and Runtime and Coordination Plane inside the AOS boundary [1]. It treats platform services, conventional operating systems, and infrastructure as external dependencies. AOS-0002 refines that model into a four-layer reference stack without enlarging the AOS ownership boundary.

For consistency throughout this specification:

- AOS Layer 1 corresponds to the AOS-0001 Control and Governance Plane.
- AOS Layer 2 corresponds to the AOS-0001 Runtime and Coordination Plane.
- AOS Layer 3 groups external system and platform services consumed by Layer 2 and, where appropriate, by Layer 1.
- AOS Layer 4 groups the physical and virtual infrastructure resources beneath those services.

Where AOS-0001 and this specification appear to differ, the interpretation that preserves the explicit AOS boundary and the separation of control from execution SHALL govern unless a versioned amendment states otherwise.

## 3.3 In Scope

This specification defines:

- four layer definitions and their ownership boundaries;
- the internal AOS boundary around Layers 1 and 2;
- cross-layer interfaces, information flow, and enforcement responsibility;
- what belongs and does not belong in every layer;
- operational, security, and reliability concerns by layer;
- a technology-neutral classification method;
- the seven mandatory Layer 1 functional responsibilities;
- canonical Layer 1 records and lifecycle semantics;
- failure behavior, conformance requirements, and deployment profiles;
- non-normative mappings of representative technologies.

## 3.4 Out of Scope

This specification does not define:

- a universal workflow language or workflow execution engine;
- a model-serving API, inference scheduler, or prompt format;
- a complete capability discovery wire protocol;

- a universal policy language or replacement for enterprise identity systems;
- a single confidence formula applicable to all tasks;
- an operating-system kernel, container runtime, or infrastructure scheduler;
- commercial packaging, billing, licensing, or user-interface requirements;
- benchmark superiority of one implementation or product.

## 3.5 Normative Language

The terms MUST, MUST NOT, REQUIRED, SHALL, SHALL NOT, SHOULD, SHOULD NOT, RECOMMENDED, MAY, and OPTIONAL are interpreted according to BCP 14 when they appear in uppercase [11, 12]. Normative requirements apply to architecture-level conformance. Examples, technology mappings, and deployment illustrations are non-normative unless explicitly labeled otherwise.

## 3.6 Architectural Versus Product Claims

An architecture defines responsibilities and constraints. A product packages implementations. A protocol defines interaction semantics. A project supplies code. None of these categories is interchangeable. A product MAY implement several layers, but it MUST declare which responsibilities it owns, which it delegates, and which it merely bundles. A product name containing "AOS," "AIOS," "agent OS," or "control plane" is not evidence of conformance.

# 4. Layering Model and Architectural Terminology

## 4.1 Layer

### Layer

A Layer is a logical responsibility domain with defined state ownership, decision authority, interfaces, failure semantics, and conformance obligations. A layer is not necessarily a process, service, repository, deployment unit, organization, or network zone.

Layer membership is determined by the primary responsibility being performed. The same software product may contain components from several layers. A Kubernetes distribution, for example, may expose Layer 3 scheduling and isolation services while running on Layer 4 compute and network resources. A runtime adapter inside AOS may translate a Layer 1 directive into a Kubernetes Job, but the Kubernetes scheduler does not thereby become the AOS Control Plane.

## 4.2 Plane

### Plane

A Plane is a coordinated set of functions that acts over a shared class of system state and interfaces. In AOS, Plane 1 governs semantic decisions and Plane 2 coordinates authorized runtime realization.

The terms Layer 1 and Control Plane are equivalent in this specification. Layer 2 and Runtime Plane are equivalent. Layers 3 and 4 are called planes for consistency in diagrams, but they are external dependency domains rather than internal AOS planes.

## 4.3 Component, Service, Provider, and Adapter

### Component

A Component is an implementation unit that performs one or more responsibilities. Components may be combined, replicated, or decomposed without changing the layer model.

### Service

A Service is a capability exposed through an operational interface. A service may be internal or external to AOS and may implement responsibilities from one or more layers.

### Provider

A Provider is a concrete implementation that realizes a capability or infrastructure function. Provider identity, version, locality, health, trust, cost, and protocol bindings may change independently from the stable capability contract.

### Capability Contract

A Capability Contract is a provider-independent, versioned semantic description of an outcome or operation, including input, output, side-effect, error, and assurance semantics. It does not contain a deployable endpoint.

### Provider Descriptor

A Provider Descriptor identifies a concrete implementation and its protocol bindings, endpoints, regions, credential requirements, health, provenance, version, and descriptor digest. Provider descriptors may change independently from the Capability Contract; any authorized binding change remains subject to the authorization-significant change rules in Section 5.5.1.

### Provider Binding

A ProviderBinding is an immutable, versioned Layer 1 selection artifact that binds a CapabilityContract to one concrete ProviderDescriptor or to an explicitly declared provider substitution set. It records the capability version; every eligible provider's descriptor identity, version, and digest, or a signed immutable provider-set snapshot digest; hard constraints; permitted substitution semantics; required protocol and locality properties; and a binding digest. A ProviderBinding is not execution authority by itself. It becomes authorized only when an active AuthorizedExecutionDirective references it after policy, trust, confidence, and approval evaluation. Layer 2 realizes an authorized ProviderBinding through runtime endpoint, session, and credential state; it MUST NOT widen the binding.

### Adapter

An Adapter translates an AOS object or directive into the interface of an external provider and translates results and evidence back into canonical AOS form. An adapter does not transfer ownership of the provider's responsibility into AOS.

## 4.4 Control, Coordination, Enforcement, and Capacity

Four verbs distinguish the layers:

- Control determines admissibility, authority, obligations, and desired action.
- Coordination realizes approved work across runtime actors and state transitions.
- Enforcement applies concrete restrictions at runtime, system-service, and infrastructure boundaries.
- Capacity supplies the compute, memory, storage, networking, and physical resources on which enforcement and execution occur.

Layer 1 owns control. Layer 2 owns coordination and execution mediation. Layer 3 supplies many concrete enforcement mechanisms. Layer 4 supplies capacity and hardware-level isolation or attestation mechanisms. Enforcement is therefore distributed, but enforcement policy originates from an authorized control decision.

## 4.5 Semantic and Mechanism Boundaries

The layer model separates semantic decisions from mechanisms. "Confidential customer data MUST remain in region us-west" is a Layer 1 policy obligation. Selecting a us-west runtime pool and attaching the obligation to an execution directive is a Layer 1 decision. Routing work to a worker and maintaining its workflow state is Layer 2. Configuring a network policy, namespace, service identity, or filesystem mount is Layer 3. Providing the physical NICs, servers, storage media, and data-center location is Layer 4.

The same requirement may therefore appear in every layer, but with a different owner and artifact. Shared concern does not imply shared authority.

## 4.6 Internal and External Boundaries

The AOS boundary is logical. A single developer binary may include Layer 1 and Layer 2 in one process. An enterprise deployment may distribute them across clusters and regions. In both cases, the boundary is preserved by explicit state ownership and interfaces.

Layers 3 and 4 remain external even when packaged by an AOS distribution. A local PostgreSQL container, vector database, model server, or message broker started by a demonstration is a convenience dependency. A conforming implementation MUST permit these dependencies to be replaced through declared provider interfaces unless its conformance profile explicitly restricts provider choice.

## 4.7 Primary-Responsibility Rule

When a technology appears to span layers, classify each component according to the question it answers:

1. Does it decide whether and why an action is permitted? Primarily Layer 1.
2. Does it coordinate the authorized action and manage its runtime lifecycle? Primarily Layer 2.
3. Does it expose a reusable system/platform service or concrete enforcement substrate? Primarily Layer 3.
4. Does it provide resource capacity or physical/virtual infrastructure? Primarily Layer 4.

If none applies cleanly, the component SHOULD be decomposed into interfaces and subcomponents before assigning a layer.

## 4.8 Architectural Role, Deployment, and Trust Domains

Layer classification identifies responsibility; it does not imply deployment ownership, network location, administrative control, or trust. A remote A2A agent may implement a Layer 2-compatible runtime role while remaining in another administrative and trust domain. An MCP or OpenAPI endpoint may expose a capability to Layer 2 while the underlying reusable service remains a Layer 3 responsibility.

Every cross-domain binding MUST declare the architectural role, operating organization, authority domain, trust anchors, protocol and schema versions, data-handling boundaries, and revocation behavior. Federation does not merge authority domains unless an explicit trust agreement says so.

Where a technology spans Layer 3 and Layer 4, the service interface, control mechanism, and reusable platform state are Layer 3; allocatable capacity, media, physical topology, and hardware trust are Layer 4.

# 5. Cross-Layer Invariants and Interfaces

## 5.1 Constitutional Invariants

The following invariants apply to every conforming profile:

1. No consequential Layer 2 execution may begin without an attributable Layer 1 decision or an explicitly declared emergency profile.
2. Layer 1 MUST NOT claim that work executed successfully without Layer 2 result evidence.
3. Layer 2 MUST NOT broaden authority, relax obligations, or substitute a capability or provider outside the active directive and ProviderBinding substitution semantics.
4. Layer 3 and Layer 4 provider availability MUST NOT be interpreted as semantic authorization.
5. Every side-effecting action MUST be attributable to an intent, actor or authority source, policy decision, execution identifier, and provider binding.
6. Delegated authority MUST NOT exceed parent authority in action scope, data scope, budget, geography, or validity.
7. Policy, trust, capability, and plan versions used for a decision MUST remain reconstructable.
8. Observability failure MUST NOT silently erase mandatory audit evidence.
9. Control decisions MUST fail according to declared risk-based behavior rather than implicit best effort.
10. Layer substitution MUST preserve the relevant interface contract and conformance evidence.

## 5.2 Interface Direction

Control and realization normally flow downward, while evidence and feedback flow upward.

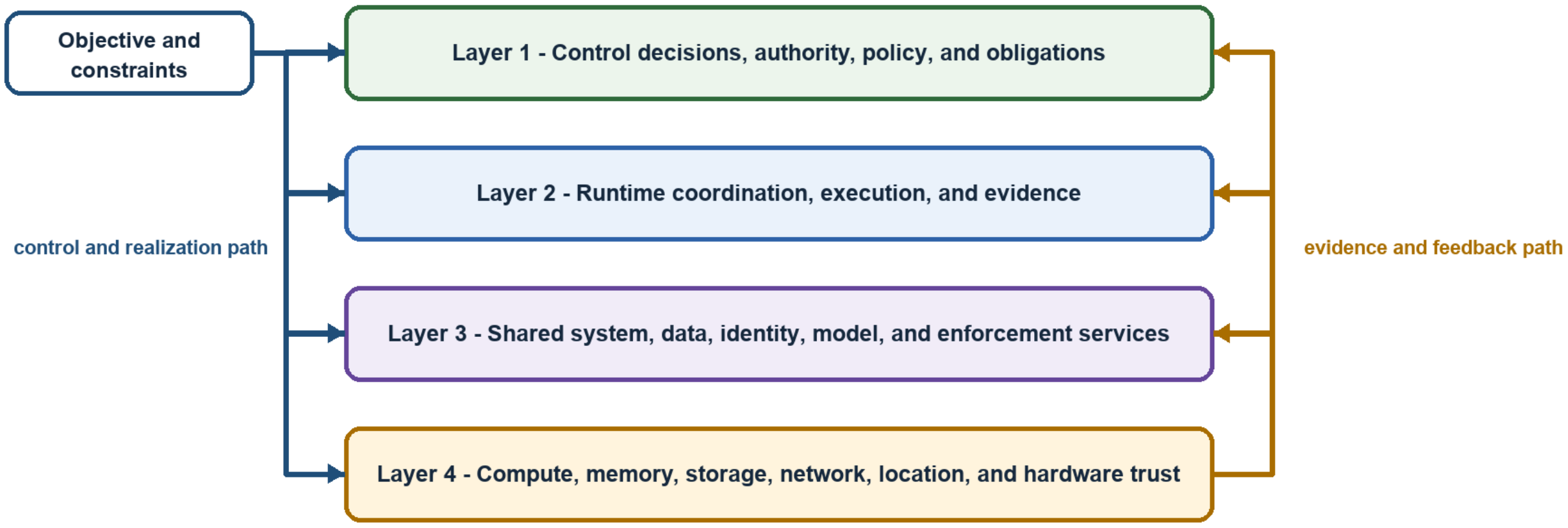

*Figure 2. Cross-layer control, realization, evidence, and feedback directions.*

Neither path is strictly synchronous. Long-running work, human approval, regional partitions, and delayed evidence require durable identifiers, versioned state, idempotent operations, and explicit leases or deadlines.

## 5.3 Required Cross-Layer Objects

At minimum, a complete operating loop requires:

- an IntentEnvelope and versioned NormalizedIntent;
- an AuthorityContext and, when authority is delegated, a DelegationContext;
- a CapabilityQuery, immutable CandidateSet, and SelectionDecision;
- a provider-independent CapabilityContract, an independently versioned ProviderDescriptor, and an immutable ProviderBinding whenever a provider or substitution set is selected for possible authorization;
- a GovernanceDecision containing distinct policy, trust, consent, authority, and approval results;
- a ConfidenceRecord and explicit control action;
- an OrchestrationPlan and immutable AuthorizedExecutionDirective;
- RuntimeEvent records, side-effect receipts, usage records, and result evidence returned from Layer 2, plus an OutcomeRecord produced by Layer 1 verification;
- SemanticAuditEvent records, portable EvidenceEnvelope objects, and correlated telemetry references.

## 5.4 Enforcement Distribution

Layer 1 defines obligations in semantic form. Layer 2 MUST either bind each obligation to an available enforcement mechanism or refuse the directive. Layer 3 reports which mechanisms were configured and their observed status. Layer 4 MAY supply attestation that the resource or environment satisfies required properties.

An obligation is not satisfied merely because the requested mechanism exists. For example, `network_egress: deny` requires evidence that the runtime environment actually applied an appropriate control. A declared but unenforced policy is a configuration defect and MUST affect confidence or execution eligibility.

## 5.5 Time, Ordering, and Causality

Wall-clock timestamps are insufficient to reconstruct distributed agency. Every layer SHOULD preserve trace context, parent-child relationships, delegation identifiers, intent and execution identifiers, and monotonic sequence or version information. Causal relationships MUST be distinguishable from coincidental time ordering [13]. Cross-region implementations MUST document clock assumptions, event-ordering guarantees, duplicate handling, and conflict resolution.

Timestamp order MUST NOT be treated as sufficient evidence of causal order. Implementations SHOULD preserve clock domain, clock offset, timestamp uncertainty, logical dependencies, and evidence provenance. When uncertainty intervals overlap, ordering SHOULD be classified as ambiguous unless supported by independent causal evidence. Causal-trace validation methods MAY evaluate temporal consistency, contradictions, missing evidence, and ordering ambiguity, but their results remain evidence rather than authorization [38].

### 5.5.1 Authorization-Significant Change and Substitution

Authorization must remain bound to the semantic dimensions that Layer 1 actually evaluated. Fine-grained authorization systems commonly bind decisions to subject, action, resource, data, environment, and transaction-specific attributes rather than to a coarse label alone [39, 40]. The following terms are normative in this specification:

- Consequential action: an operation that creates an external side effect, changes privileged or security-relevant state, discloses or deletes protected data, changes authority or delegation, incurs a bounded financial or resource commitment, is difficult to reverse, or is otherwise classified as consequential by the active profile.
- Authorization-significant change: a change to a field or condition on which authorization, approval, trust, confidence, or a mandatory obligation depended. At minimum this includes capability contract or operation, protected resource or data scope, purpose, side-effect class, approved input values or digests, authority or delegation scope, provider binding when provider-specific properties matter, region or locality, credential scope, amount or budget bounds, mandatory obligations, approval conditions, and validity.
- Equivalent substitution: a replacement explicitly permitted by the active directive or ProviderBinding substitution rule. Semantic similarity, common product category, registry presence, or a shared capability name alone does not establish equivalence.

An AuthorizedExecutionDirective MUST identify its authorization-significant fields or reference the profile that defines them, and MUST declare any dimensions that Layer 2 MAY vary without reauthorization. Layer 2 MAY select a different provider only when the active ProviderBinding contains an explicit substitution set or rule and the replacement preserves the same CapabilityContract semantics, hard constraints, authority, mandatory obligations, side-effect class, data-handling and locality requirements, and required trust or assurance properties. Any change outside those declared substitution semantics MUST return to Layer 1 for re-evaluation before the affected consequential action.

## 5.6 Responsibility Summary

*Table 2. Responsibility Summary.*

| Layer | Primary question | Owns | Does not own |
| --- | --- | --- | --- |
| **L1 Control** | What should happen, under whose authority, and under which constraints? | Intent, decisions, obligations, selection rationale, authorized provider bindings, confidence actions, audit requirements | Workflow execution, process scheduling, model serving, infrastructure allocation |
| **L2 Runtime** | How is the authorized work coordinated and assured? | Execution lifecycle, runtime state, binding realization and provider sessions, retries, context delivery, side-effect receipts | Organizational policy authorship, identity source of truth, physical resource capacity |
| **L3 System Services** | Which reusable services and enforcement mechanisms realize runtime requirements? | OS/platform services, data/model/identity/messaging services, concrete isolation and service interfaces | Semantic intent, capability eligibility, business authorization |
| **L4 Infrastructure** | Which resources and physical/virtual foundations provide capacity? | Compute, accelerators, memory, storage media, network fabric, facilities, hardware trust | Agent plans, workflow state, semantic policy, capability selection |

# 6. Layer 1 - Control Plane

## 6.1 Definition

### Control Plane

The Control Plane is the AOS responsibility domain that converts objectives, authority, policy, system state, and evidence into deterministic, versioned, and auditable guidance for runtime execution.

Layer 1 answers three constitutional questions: what outcome is being pursued, whether the proposed action is admissible, and which constraints and evidence obligations must accompany execution. It is positioned above runtime execution systems and remains protocol-, provider-, model-, workflow-, cloud-, and operating-system-neutral.

## 6.2 What Belongs in Layer 1

Layer 1 includes:

- capture, preservation, and normalization of intent;
- authority, consent, delegation, and purpose evaluation;
- capability discovery, feasibility filtering, ranking, and provider selection rationale;
- policy evaluation and obligation generation;
- contextual trust assessment for actors, providers, artifacts, and environments;
- risk classification and confidence action selection;
- orchestration guidance, plan constraints, checkpoints, and bounded recovery guidance;
- human approval requirements and decision recording;
- semantic audit event generation, lineage, provenance, and retention obligations;
- observability requirements, correlation, and operational feedback interpretation;
- quotas, cost boundaries, regional constraints, and control-plane reconciliation;
- issuance, suspension, revision, revocation, and closure of AuthorizedExecutionDirectives.

## 6.3 What Does Not Belong in Layer 1

Layer 1 does not own:

- execution of workflows, tools, APIs, agents, or model calls as the executor of record;
- process, thread, container, or worker lifecycle;
- runtime queues, leases, scheduling, backpressure, or traffic load balancing;
- model hosting, token generation, embedding computation, or accelerator scheduling;
- durable application memory or vector storage as a database service;
- operating-system access control, filesystem isolation, network enforcement, or syscall filtering;
- infrastructure provisioning, cluster capacity, storage media, or physical facilities;
- enterprise identity as a source of truth;
- policy authoring systems that are external organizational authorities, although Layer 1 consumes and evaluates their policy through adapters.

Layer 1 MAY call an external model or evaluator to assist intent interpretation, ranking, or plan generation. Such inference is an external capability. Its output MUST be schema-validated, policy-evaluated, evidence-linked, and treated as advisory until accepted by deterministic control logic. Hosting or executing the model remains outside Layer 1.

## 6.4 State Ownership

Layer 1 owns authoritative versions of:

- original and normalized intent records;
- authority and delegation references used for each decision;
- capability and provider snapshots used for selection;
- policy decisions, trust assessments, and attached obligations;
- confidence evidence and selected control actions;
- orchestration plans and AuthorizedExecutionDirectives;
- human decision records;
- semantic audit events and references to operational telemetry;
- control lifecycle, revisions, revocations, and reconciliation state.

Layer 1 does not own the runtime's internal queue or workflow state. It references that state through execution identifiers and events.

## 6.5 Operational Concerns

Layer 1 MUST address multi-tenancy, policy consistency, registry freshness, idempotency, deterministic replay of control decisions, distributed caching, regional placement, human wait states, revocation propagation, quotas, rate limits, control-plane backpressure, and version compatibility. High request volume does not justify bypassing policy or audit. Implementations SHOULD separate latency-sensitive online decisions from slower policy administration, evidence retention, and analytical functions.

## 6.6 Security Concerns

Layer 1 is a high-value target because it can authorize or deny consequential action. Implementations MUST authenticate callers, authorize control operations, isolate tenants, protect policy and trust state, prevent confused-deputy behavior, preserve delegation scope, validate capability metadata, protect secret references, and record administrative changes. Policy authorship, policy approval, execution request, and high-impact approval SHOULD support separation of duties.

Compromise of Layer 1 can convert legitimate runtime capacity into unauthorized action. Control-plane administrative paths therefore require stronger identity, change control, evidence retention, and incident response than ordinary read-only application paths.

## 6.7 Reliability Concerns

Layer 1 reliability includes decision correctness, policy-version consistency, registry and evidence freshness, directive uniqueness, revocation safety, and availability. For high-impact actions, unavailable mandatory authority, policy, trust, or audit dependencies MUST fail closed. Lower-impact profiles MAY use bounded cached decisions if policy explicitly permits them and the cache carries version, age, scope, and revocation semantics.

The Control Plane SHOULD support stateless replicas over durable shared state or another architecture that preserves one authoritative decision history. Active-active deployments MUST define conflict handling for policy activation, approvals, quotas, intent revision, and revocation.

## 6.8 Representative Technologies

Potential Layer 1 building blocks include capability registries, OPA or Cedar policy adapters, trust and attestation services, enterprise IAM integrations, schema validators, risk engines, approval systems, provenance stores, event logs, OpenTelemetry control-plane instrumentation, and AOS-specific decision services. These technologies implement portions of Layer 1; none alone constitutes the complete Control Plane.

# 7. Layer 2 - Runtime Plane

## 7.1 Definition

### Runtime Plane

The Runtime Plane is the AOS responsibility domain that accepts authorized directives and coordinates their realization across agents, workflows, tools, models, humans, context, memory, and execution resources while preserving attached constraints and evidence.

Layer 2 is inside the AOS boundary because agentic coordination requires semantic runtime state that conventional operating systems and infrastructure schedulers do not own. It is nevertheless distinct from Layer 1: the runtime realizes decisions but does not originate unrestricted authority.

## 7.2 What Belongs in Layer 2

Layer 2 includes:

- agent creation, start, suspend, resume, cancellation, and termination;
- workflow and task coordination, dependencies, durable checkpoints, and compensation;
- realization of authorized ProviderBindings through concrete endpoints, sessions, and protocol adapters, including selection within an explicitly authorized substitution set;
- invocation of models, tools, APIs, workflows, humans, and remote agents;
- context assembly and delivery under Layer 1 scope and classification constraints;
- runtime memory access coordination and state handles;
- task queues, worker leases, retries, timeouts, cancellation, and idempotent side-effect handling;
- scheduling across runtime pools and eligible resource providers;
- traffic routing, rate limiting, concurrency control, flow control, and backpressure;
- enforcement mediation for policy obligations at invocation and delegation boundaries;
- runtime assurance, output validation, health checks, and failure detection;
- emission of runtime events, usage, side-effect receipts, and result evidence.

## 7.3 What Does Not Belong in Layer 2

Layer 2 does not own:

- the authoritative business objective or organizational policy;
- the enterprise identity directory or legal consent authority;
- unrestricted capability eligibility decisions;
- silent relaxation of Layer 1 obligations or expansion of delegation;
- model weights, inference serving infrastructure, database engines, or identity-provider internals;
- operating-system process and resource primitives themselves;
- physical compute, storage, network, or facility capacity.

A runtime MAY include local planning or reasoning loops, but any authorization-significant change not explicitly permitted by the active directive MUST return to Layer 1 for re-evaluation before the affected consequential action.

## 7.4 State Ownership

Layer 2 owns execution instances, task and workflow state, leases, checkpoints, runtime provider sessions and resolved endpoints that realize authorized ProviderBindings, adapter sessions, runtime context handles, retry counters, cancellation state, stream state, and observed side-effect receipts. It references the immutable directive, ProviderBinding, and control records that authorized the execution.

Layer 2 MUST record actual execution separately from the proposed plan. A plan is guidance; the execution history is evidence.

## 7.5 Operational Concerns

Layer 2 concerns include durable execution, worker availability, queue fairness, head-of-line blocking, provider rate limits, streaming, concurrency, retry storms, long-running work, human wait states, partial side effects, compensation, state recovery, version rollout, locality, and heterogeneous protocols. Runtime implementations SHOULD be replaceable without changing Layer 1 intent or policy semantics.

## 7.6 Security Concerns

Layer 2 is the primary mediation point for credentials and external side effects. It MUST authenticate directives, validate scope and expiry, resolve credentials by reference, prevent arbitrary command injection, isolate tenants and workloads, preserve data classification, enforce egress and provider restrictions, and minimize delegated privileges. Runtime workers SHOULD use workload identities rather than shared static secrets.

## 7.7 Reliability Concerns

Layer 2 reliability includes durable state transitions, lease safety, duplicate suppression, bounded retry, idempotency, cancellation, checkpoint recovery, provider failover, stream resumption, and verifiable side-effect status. Exactly-once execution cannot be assumed across arbitrary external systems; implementations MUST declare whether they provide at-most-once, at-least-once, effectively-once, or compensating semantics for each operation class.

## 7.8 Representative Technologies

Agent frameworks, durable workflow engines, distributed task systems, runtime workers, protocol gateways, Ray, Temporal, LangGraph, AutoGen, CrewAI, and custom agent runtimes can implement Layer 2 responsibilities. Kubernetes Jobs, Slurm jobs, serverless functions, or local processes may serve as execution providers beneath a Layer 2 scheduler. None automatically becomes Layer 1 merely because it selects a next step.

## 7.9 Memory and Context Access Contract

Layer 2 coordinates context construction and memory access; Layer 3 providers store, index, retrieve, or delete the underlying data. A provider-neutral memory-access request SHOULD identify the tenant or authority domain, intent, execution and directive references, operation, purpose, data classification, consent or authority references, namespace, query or content digest, filters, freshness and result bounds, locality, retention, redaction, and budget obligations.

A memory-access result SHOULD identify the provider and operation, result or content references, provenance, source and schema versions, freshness, applied filters and obligations, quality or uncertainty indicators, usage, and an enforcement receipt. Missing or unverifiable tenant, purpose, authority, or classification context MUST fail explicitly. Replacing a compatible Layer 3 storage provider MUST NOT change these semantics or weaken tenant isolation, provenance, deletion, retention, or audit obligations.

# 8. Layer 3 - System Services Plane

## 8.1 Definition

### System Services Plane

The System Services Plane supplies reusable operating-system and platform services that realize runtime requests and expose concrete execution, identity, data, communication, model, isolation, and telemetry mechanisms.

Layer 3 is outside the AOS boundary. AOS consumes its services through adapters and provider interfaces. Layer 3 may be supplied by the customer, a cloud provider, an operating-system vendor, an open-source platform, or a managed service.

## 8.2 Service Classes

Layer 3 contains two related classes:

- Host and execution services: Linux, Windows, process and thread primitives, containers, virtual machines, filesystems, networking stacks, service meshes, device interfaces, and local security mechanisms.
- Shared platform services: identity providers, secret managers, policy decision points, relational and non-relational databases, object stores, vector stores, caches, model-serving endpoints, message brokers, event streams, API gateways, telemetry collectors, and enterprise integration services.

These classes share one architectural property: they expose reusable mechanisms or services but do not own the semantic objective or business authorization for an agentic action.

## 8.3 What Belongs in Layer 3

Layer 3 includes:

- process, thread, filesystem, socket, namespace, container, virtual-machine, and device APIs;
- Linux cgroups, seccomp, LSM mechanisms, Windows Job Objects, and equivalent enforcement substrates;
- container runtimes, Kubernetes, service meshes, infrastructure schedulers, and cluster service APIs;
- enterprise identity, token, certificate, key, secret, and workload-identity services;
- databases, caches, vector databases, knowledge stores, object stores, and storage services;
- LLM, embedding, reranking, and other model-serving systems;
- queues, pub/sub, event buses, streams, email, collaboration, and integration services;
- metrics, logging, tracing, profiling, alerting, SIEM, and observability backends;
- service discovery, DNS, API management, and network service abstractions.

## 8.4 What Does Not Belong in Layer 3

Layer 3 does not own:

- user or organizational intent;
- capability selection rationale under semantic constraints;
- the authoritative decision that a specific action is permitted;
- agent-specific workflow or delegation lifecycle unless a Layer 2 runtime is explicitly built on top;
- cross-capability confidence actions;
- physical resource capacity and facilities.

An identity provider authenticates a principal; it does not by itself decide whether an agent may pay an invoice. A vector database stores and retrieves vectors; it does not decide whether retrieved records are permitted context for the current intent. A model server generates output; it does not authorize the resulting side effect.

## 8.5 State Ownership

Layer 3 owns service-specific state: accounts, tokens, database records, indexes, model endpoints, queues, network configuration, process metadata, telemetry storage, secrets, and enforcement configuration. Layer 1 and Layer 2 retain references, versions, receipts, and policy-relevant evidence rather than assuming ownership of the entire service state.

## 8.6 Operational Concerns

Layer 3 concerns include service discovery, API compatibility, authentication, capacity, replication, backup, upgrade, schema evolution, rate limits, consistency, locality, service quotas, patching, dependency health, and provider-specific failure behavior. AOS adapters SHOULD normalize only what is needed for interoperability and MUST preserve provider-specific semantics that affect safety or correctness.

## 8.7 Security Concerns

Layer 3 implements many concrete controls: workload identity, encryption, secret custody, access control, network policy, process isolation, data retention, and audit export. These controls MUST be configured from authorized obligations and SHOULD produce evidence that Layer 1 and Layer 2 can correlate. Bypass prevention generally requires Layer 3 network and identity restrictions so external capabilities accept calls only from approved AOS runtime identities.

## 8.8 Reliability Concerns

Layer 3 reliability is service-specific: database consistency and recovery, model endpoint availability, queue durability, identity availability, secret-manager reachability, network convergence, and operating-system stability. Layer 3 outages may force Layer 2 retry or failover and Layer 1 re-selection. AOS MUST NOT hide provider uncertainty behind a generic healthy status.

## 8.9 Representative Technologies

Representative Layer 3 technologies include Linux, Windows, systemd, containerd, Kubernetes, Slurm, Istio, Linkerd, PostgreSQL, Redis, Qdrant, Pinecone, Milvus, Weaviate, object storage, vLLM, Triton Inference Server, Ollama, Kafka, NATS, OpenTelemetry Collector, Prometheus, Grafana, Vault, Entra ID, Okta, Auth0, and cloud-managed equivalents. The list is illustrative and does not imply conformance endorsement.

# 9. Layer 4 - Infrastructure Plane

## 9.1 Definition

### Infrastructure Plane

The Infrastructure Plane supplies the physical and virtual resource capacity, connectivity, placement domains, and hardware-level trust foundations on which system services and runtime execution depend.

Layer 4 is outside the AOS boundary. AOS may express resource and locality requirements and receive capacity or attestation evidence, but it does not redefine the hardware, cloud, or facility control systems that realize them.

## 9.2 What Belongs in Layer 4

Layer 4 includes:

- CPUs, GPUs, TPUs, NPUs, FPGAs, and other accelerators;
- memory hierarchies including DRAM, HBM, persistent memory, and caches;
- block, file, object, and archival storage media and arrays;
- Ethernet, InfiniBand, CXL, RoCE, switches, routers, network interface devices, and interconnect fabrics;
- bare-metal servers, virtual machines as allocatable infrastructure resources, cloud instances, and edge devices;
- regions, zones, data centers, on-premises sites, sovereign locations, and edge locations;
- power, cooling, racks, sensors, and facility systems;
- hardware roots of trust, TPMs, secure enclaves, attestation devices, and firmware controls;
- time and synchronization appliances where they are infrastructure resources.

## 9.3 What Does Not Belong in Layer 4

Layer 4 does not own:

- agent identity, intent, plans, policies, trust decisions, or confidence;
- workflow, task, or runtime lifecycle;
- database, model-serving, messaging, or identity service semantics;
- application-level authorization or data-purpose limitation;
- provider selection among semantically equivalent capabilities.

An accelerator can enforce memory isolation or provide attestation evidence, but it cannot determine whether the business objective is authorized. A cloud region provides locality; Layer 1 decides whether that locality satisfies policy.

## 9.4 State Ownership

Layer 4 owns resource inventory, topology, allocation, hardware health, firmware state, physical location, power and thermal state, and hardware-level attestation. Higher layers consume abstractions and evidence rather than direct physical state whenever possible.

## 9.5 Operational Concerns

Layer 4 concerns include procurement, capacity planning, placement, topology, utilization, firmware, hardware lifecycle, power, cooling, failure domains, physical access, and cloud resource availability. AI workloads add accelerator fragmentation, high-bandwidth memory pressure, interconnect bottlenecks, and energy constraints.

## 9.6 Security Concerns

Layer 4 security includes secure boot, firmware integrity, device isolation, hardware attestation, encrypted memory where available, physical security, tenant separation, and supply-chain assurance. Hardware evidence is an input to Layer 1 trust but does not replace identity, policy, or runtime controls.

## 9.7 Reliability Concerns

Layer 4 reliability includes component failure, redundancy, repair, network partition, storage durability, power continuity, cooling, capacity exhaustion, and regional disaster. Layer 2 and Layer 3 SHOULD expose these conditions through stable service abstractions; Layer 1 SHOULD reason about their impact through health, locality, and trust evidence rather than hardware-specific logic.

## 9.8 Representative Technologies

Representative Layer 4 technologies include x86 and ARM CPUs, NVIDIA and AMD GPUs, Google TPUs, NPUs, FPGA accelerators, CXL memory, NVMe storage, SAN and NAS systems, Ethernet and InfiniBand fabrics, bare-metal servers, public-cloud compute and storage resources, edge appliances, data-center power and cooling systems, and hardware security modules.

# 10. Boundary Resolution and Industry Classification

## 10.1 Agent Frameworks

An agent framework supplies programming abstractions for reasoning loops, tool binding, agent communication, prompts, memory access, or multi-agent coordination. Its primary responsibility is Layer 2. A framework becomes Layer 1 only for the components that implement explicit intent, policy, trust, authority, confidence, and evidence contracts. A local guardrail callback or model-based router is insufficient to establish complete control-plane responsibility.

## 10.2 Workflow Engines

A workflow engine manages steps, dependencies, timers, retries, durable state, and compensation. It is principally Layer 2. A workflow definition may encode policy-like conditions, but this does not make the engine the organizational policy authority. Layer 1 supplies the authorized plan and obligations; the workflow engine realizes them.

## 10.3 Agent Runtimes

An agent runtime manages active agent instances, tool and model invocation, context, state, routing, concurrency, and runtime assurance. It is Layer 2. An SDK that only constructs prompts and invokes a model is a narrow runtime library rather than a complete Runtime Plane.

## 10.4 AI Operating Systems

The term "AI operating system" is used for model-serving stacks, accelerator schedulers, desktop assistants, agent frameworks, and governance products. Under this specification, an AOS-conformant implementation MUST declare Layer 1 and Layer 2 responsibilities and preserve their boundary. A model-serving platform is principally Layer 3. An accelerator scheduler is Layer 3 over Layer 4. An agent framework is Layer 2. A governance dashboard without runtime directives is a Layer 1 tool, not a complete AOS.

## 10.5 Infrastructure Platforms

Infrastructure platforms provide cluster, cloud, networking, storage, and execution substrates. They occupy Layers 3 and 4. Kubernetes reconciles declared container workload state and supplies scheduling, networking, and isolation mechanisms [10]; it does not understand the semantic authority or success criteria of an agentic intent. AOS may use Kubernetes without redefining Kubernetes as the agent control plane.

## 10.6 Databases, Vector Stores, and Memory Systems

Database and vector-store engines are Layer 3. They may hold application memory, knowledge, embeddings, audit records, or runtime state. The data's meaning does not move the engine into Layer 1. AOS MAY define governed connections, query obligations, usage evidence, and tenant filters, but customers SHOULD be able to bring their own compatible service. AOS needs a provider contract, not ownership of one database product.

## 10.7 Models and Model Serving

Models are capabilities. Model-serving systems are Layer 3 services. Model and accelerator scheduling is Layer 3 over Layer 4. A model may assist Layer 1 normalization or Layer 2 planning, but probabilistic output is not a control decision until validated and accepted under deterministic policy and authority constraints.

## 10.8 Identity and Policy Systems

Enterprise identity providers, directories, certificate systems, secret managers, and general policy engines are Layer 3 services. Layer 1 consumes their assertions and decisions in the context of an AOS intent. AOS SHOULD integrate with identity rather than invent a new identity source of truth. Similarly, AOS SHOULD expose policy adapter interfaces rather than require one policy language.

## 10.9 Classification Examples

*Table 3. Classification Examples.*

| Technology or function | Primary layer | Boundary note |
| --- | --- | --- |
| **LangGraph, AutoGen, CrewAI** | L2 | Agent/workflow coordination; may host narrow L1 plugins |
| **Temporal** | L2 | Durable workflow realization; organizational policy remains L1 |
| **MCP server** | L2 or L3 | L2-facing invocation endpoint when bound to agentic execution; underlying reusable service mechanisms may remain L3. Deployment and trust domain are declared separately. |
| **A2A agent** | L2-compatible | Runtime actor exposed through an agent protocol; it may remain outside the local deployment, administrative, and trust domains. |
| **OpenAPI business service** | L3 | External system service consumed as a capability |
| **OPA or Cedar** | L3 provider to L1 | Policy evaluation service; AOS owns contextual decision integration |
| **Kubernetes or Slurm** | L3 | Platform workload and resource scheduler beneath AOS runtime; semantic agent scheduling and execution coordination remain L2. |
| **Linux or Windows** | L3 | Host execution, process, filesystem, network, and isolation mechanisms |
| **PostgreSQL or Qdrant** | L3 | Replaceable customer or provider data service; not part of the AOS boundary merely because a profile bundles it. |
| **vLLM, Triton, Ollama** | L3 | Model-serving services |
| **GPU, TPU, NPU, network fabric** | L4 | Infrastructure capacity |
| **AOS Layer 1 implementation** | L1 | Semantic governance and decision authority |
| **AOS runtime agent and workers** | L2 | Authorized execution and runtime evidence |

# 11. Control Plane Functional Architecture

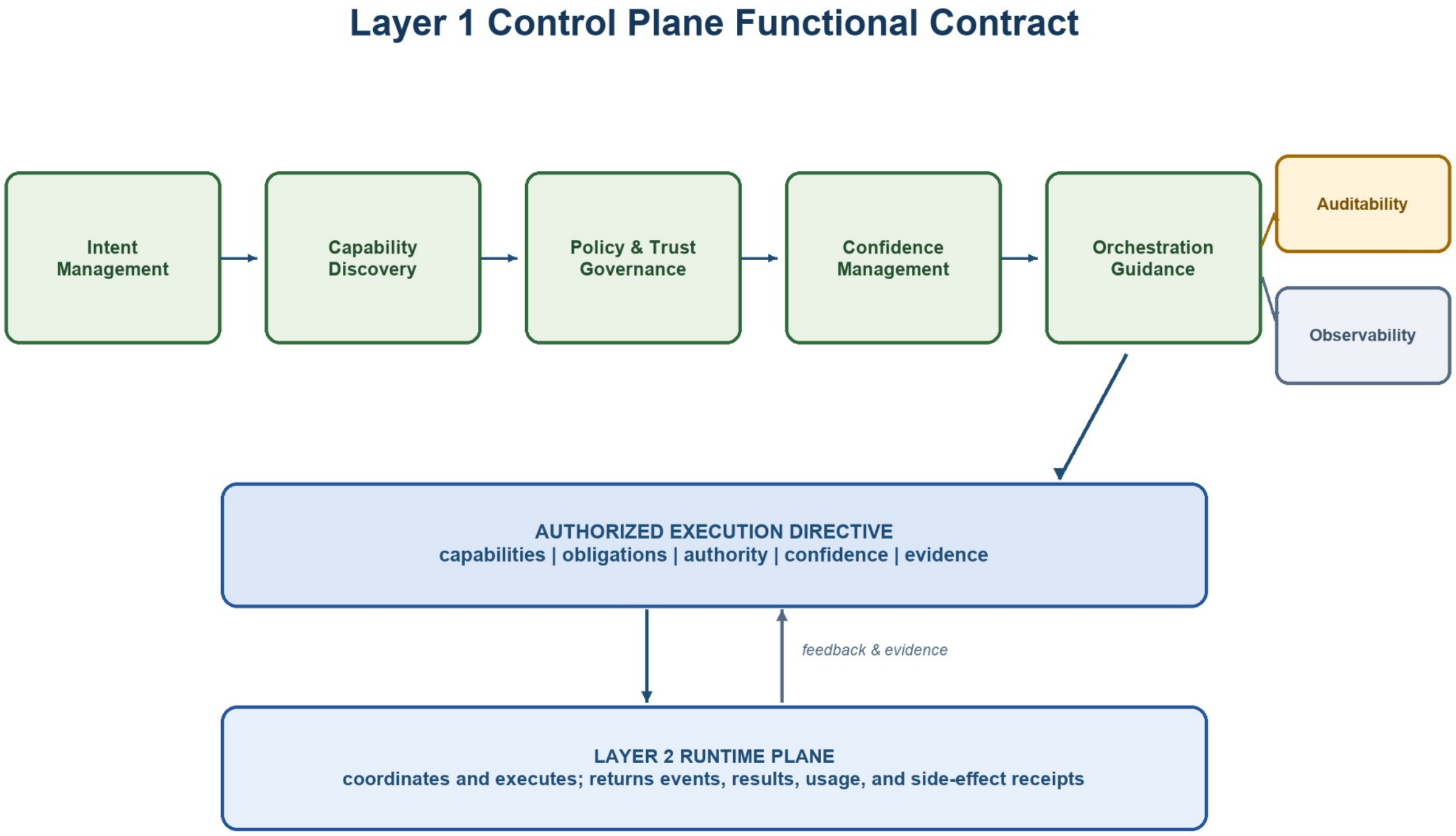

*Figure 3. Layer 1 converts intent, capability, governance, and confidence decisions into an AuthorizedExecutionDirective; Layer 2 returns execution evidence and feedback.*

## 11.1 Role

The Control Plane converts an objective into an authorized, bounded, evidence-bearing directive and continuously reconciles runtime evidence against the assumptions under which that directive was issued. It is a governance and coordination layer above execution systems.

The Control Plane is not required to be one centralized service. Its functions may be embedded, modular, replicated, regional, or federated. Logical decomposition does not relax the requirement for one attributable decision chain.

## 11.2 Functional Components

The seven mandatory functional responsibilities are:

*Table 4. Functional Components.*

| Component | Primary responsibility | Principal output |
| --- | --- | --- |
| **Intent Management** | Preserve and normalize objectives and constraints | NormalizedIntent |
| **Capability Discovery** | Resolve required outcomes to feasible candidates | CandidateSet and SelectionDecision |
| **Policy and Trust Governance** | Evaluate authority, rules, trust, consent, and obligations | AuthorityContext, DelegationContext, and GovernanceDecision |
| **Confidence Management** | Convert evidence and uncertainty into a control action | ConfidenceRecord |
| **Orchestration Guidance** | Produce bounded plans, checkpoints, and directives | OrchestrationPlan and AuthorizedExecutionDirective |
| **Auditability** | Preserve decision evidence, lineage, and accountability | SemanticAuditEvent and EvidenceEnvelope |
| **Observability** | Define and correlate operational telemetry | TelemetryObligation and OperationalSignal |

An implementation MAY combine components, but its external behavior MUST make each responsibility and output reconstructable.

## 11.3 Decision Pipeline and Feedback Loop

The components form a loop rather than a one-way pipeline:

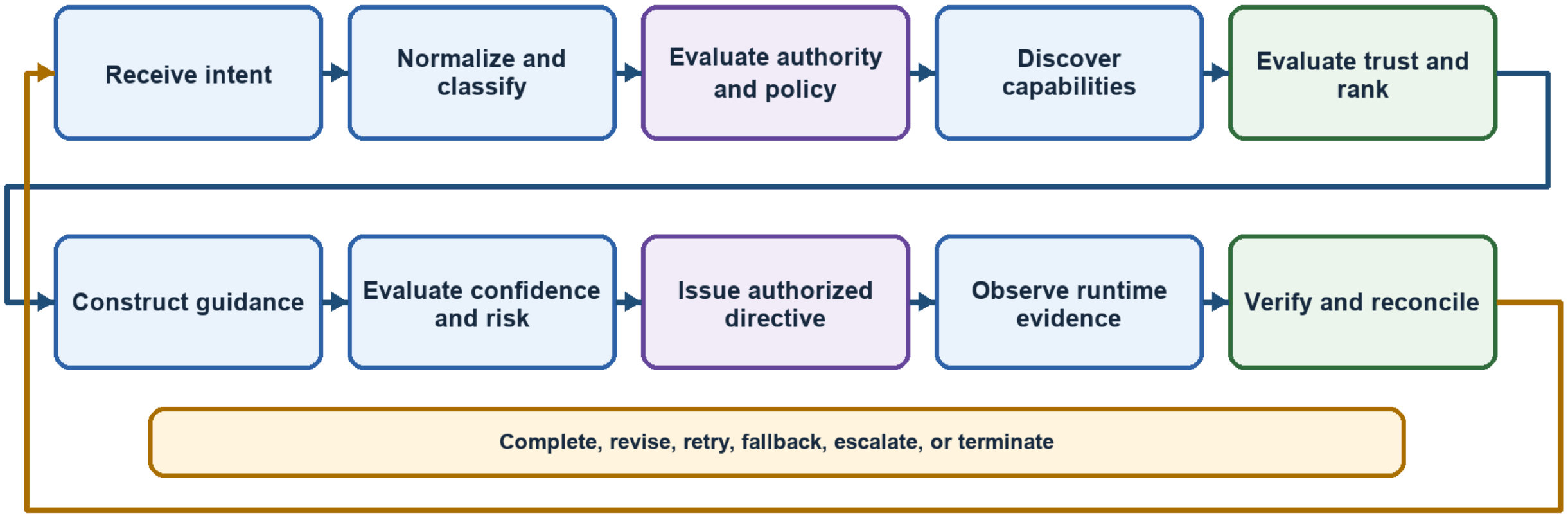

*Figure 4. Control Plane decision pipeline and runtime feedback loop.*

Implementations MAY change the internal evaluation order when dependencies require it. For example, preliminary discovery may precede final policy evaluation because provider region and data handling are policy inputs. The final directive MUST reference the exact snapshots and decisions used.

## 11.4 Deterministic Control Around Probabilistic Assistance

Intent interpretation, semantic matching, plan generation, and outcome evaluation may use probabilistic models. The Control Plane MUST surround those operations with deterministic validation:

- input and output schemas;
- bounded candidate and plan sizes;
- explicit allowed operations;
- authority and policy evaluation;
- versioned prompts, models, and evaluator profiles when models are used;
- confidence and ambiguity representation;
- retry and fallback limits;
- evidence and human-review thresholds.

A free-form model response is not an AuthorizedExecutionDirective.

## 11.5 Component Independence

No component may assume that another component succeeded because an API returned success. Each output carries a status, version, evidence references, and validity interval. Capability Discovery does not treat registry presence as trust. Policy Governance does not treat identity authentication as sufficient authority. Confidence Management does not treat policy allow as proof of correctness. Auditability does not treat an observability span as complete legal evidence.

# 12. Intent Management

## 12.1 Purpose

Intent Management captures the original objective, preserves its evidence, and produces a structured interpretation suitable for policy, discovery, planning, verification, and audit. It separates what outcome is desired from how the outcome will be implemented.

Intent Management MUST preserve the original submission. Normalization creates a new versioned interpretation and MUST NOT silently rewrite the source objective.

## 12.2 Inputs

Inputs include:

- natural-language, structured, event-driven, or policy-triggered objectives;
- authenticated principal, identity evidence, and preliminary authority or delegation references;
- tenant, organization, workspace, and purpose context;
- explicit constraints, budgets, deadlines, regions, data classifications, and approvals;
- references to relevant context and prior intent state;
- expected outcomes and success criteria;
- source channel, correlation identifier, and idempotency key.

Intent Management may use preliminary identity and authority evidence to constrain interpretation, but it does not establish effective execution authority. Policy and Trust Governance produces the verified AuthorityContext after the normalized action, resource, purpose, and relevant provider context are known. Preliminary authority evidence MUST NOT authorize execution.

## 12.3 Outputs

Outputs include:

- an immutable IntentEnvelope containing the original objective;
- a NormalizedIntent with canonical goal, constraints, assumptions, success criteria, and temporal requirements;
- an ambiguity and contradiction report;
- preliminary risk, side-effect, and data-classification indicators;
- references to the authority and policy contexts that MUST be evaluated;
- a status of normalized, clarification_required, rejected, or superseded.

## 12.4 Data Model

```
intent:
  id: int-2026-0731-001
  tenant_id: acme
  source:
    actor: user-42
    channel: api
    submitted_at: 2026-07-31T15:00:00Z
  original_objective: "Review invoice 8841 and pay it if valid"
  normalized_goal: validate_and_conditionally_pay_invoice
  constraints:
    currency: USD
    max_amount: 5000
    allowed_regions: [us-west]
    data_classification: confidential
  success_criteria:
    - invoice_fields_verified
    - vendor_and_purchase_order_match
    - payment_receipt_or_explained_nonpayment
  assumptions:
    - id: asm-1
      statement: "pay means submit through the approved treasury provider"
      source: inferred
```

```
    confidence: 0.82
ambiguity: medium
authority_input_ref: auth-claims-771
version: 1
```

The model SHOULD distinguish explicit constraints from inferred defaults. Every inferred material constraint MUST record its source, confidence, and whether confirmation is required.

## 12.5 Operational Lifecycle

The minimum lifecycle is:

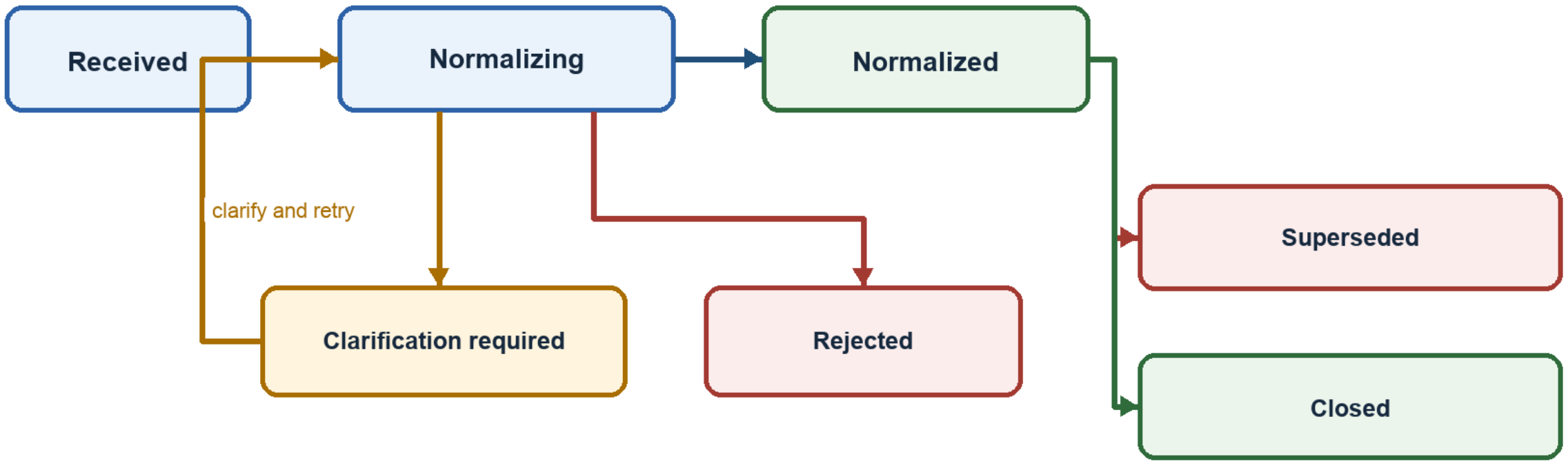

*Figure 5. Intent normalization, clarification, rejection, supersession, and closure lifecycle.*

Retries create new processing attempts but do not create a new intent version unless the normalized interpretation changes. User clarification or changed constraints create a new version linked to the previous version.

## 12.6 Failure Handling

Intent Management MUST handle:

- unparseable or unsupported input by requesting a structured resubmission or human clarification;
- contradictory hard constraints by rejecting normalization with an explicit conflict set;
- unavailable semantic parser by using deterministic parsing where possible or entering clarification_required;
- replayed submissions through idempotency keys and content digests;
- stale context references by recording the missing dependency and preventing authorization;
- prompt injection or embedded instructions in referenced content by separating source data from authoritative objective fields;
- excessive scope by requiring decomposition or explicit confirmation.

High-impact intent MUST NOT proceed on material inferred assumptions that lack policy-permitted confidence or approval.

## 12.7 Normative Requirements

- The original objective MUST be immutable.
- Every interpretation MUST be versioned and attributable.
- Success criteria MUST be explicit enough to evaluate outcome completion.
- Ambiguity MUST be represented rather than hidden.
- Intent normalization MUST NOT invoke external side effects.

# 13. Capability Discovery

## 13.1 Purpose

Capability Discovery finds and evaluates anything executable that may satisfy a required outcome: agents, tools, APIs, skills, workflows, services, models, knowledge sources, data providers, human services, and execution endpoints. Discovery operates over stable capability contracts rather than vendor names or framework-specific objects.

Discovery answers what can perform the required function. It does not by itself authorize use.

## 13.2 Inputs

Inputs include:

- normalized intent and required capability expressions;
- input, output, side-effect, and error contracts;
- data classification, region, protocol, latency, cost, and reliability constraints;
- authority, policy, consent, and delegation context;
- capability registry snapshots and federated registry sources;
- provider health, version, provenance, trust, and assurance evidence;
- runtime availability and locality summaries from Layer 2;
- ranking weights and fallback requirements.

## 13.3 Outputs

Outputs include:

- a CapabilityQuery;
- an immutable CandidateSet with registry snapshot identifier;
- feasibility decisions and rejection reasons for each candidate;
- ranked candidate bindings with score components;
- a SelectionDecision and immutable ProviderBinding, or a no_feasible_candidate result;
- required protocol adapter, credentials, runtime pool, and obligations;
- CapabilityContract version, ProviderDescriptor digest, ProviderBinding version, and evidence digests used for selection.

## 13.4 Data Model

```
selection:
  id: sel-92
  intent_id: int-2026-0731-001
  required_capability: finance.vendor.verify
  registry_snapshot: reg-acme-20260731-1502
  capability_contract: finance.vendor.verify@3
  hard_constraints:
    protocols: [http, mcp, a2a]
    allowed_regions: [us-west]
    required_security: [tenant-isolated, encrypted]
    min_trust: 0.80
  candidates:
    - provider_id: erp-openapi-west
      feasible: true
      score:
        semantic_fit: 0.96
        trust: 0.91
        reliability: 0.99
        latency: 0.87
        cost: 0.94
    - provider_id: public-vendor-agent
      feasible: false
      rejected_by: [data_residency, trust_threshold]
  selected_provider: erp-openapi-west
  provider_binding_id: bind-erp-openapi-west-7
  substitution_mode: exact
  provider_descriptor_digest: sha256:...
  provider_binding_version: 7
```

Candidate scores SHOULD retain component values. A single opaque rank is insufficient for audit and policy review.

## 13.5 Operational Lifecycle

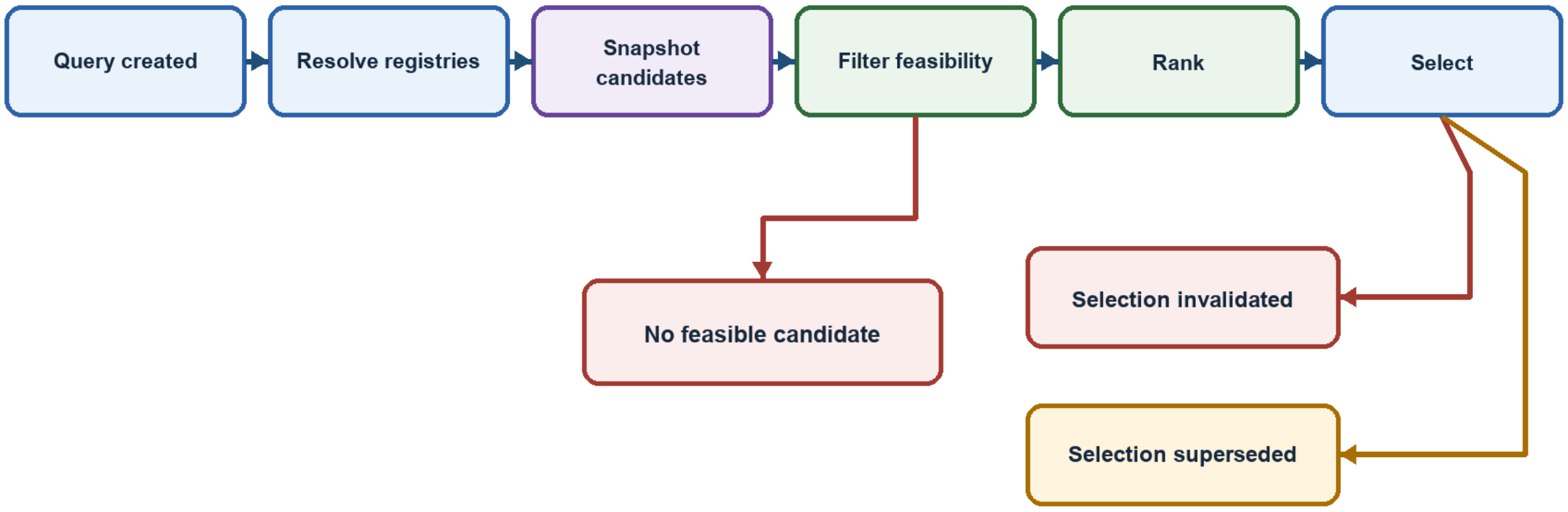

*Figure 6. Capability discovery, filtering, ranking, selection, and invalidation lifecycle.*

Selection validity is bounded by ProviderBinding version, descriptor version, registry snapshot, health freshness, trust validity, runtime availability, and policy version. An authorization-significant change before execution requires re-evaluation.

## 13.6 Failure Handling

Capability Discovery MUST handle:

- registry unavailable by using a policy-permitted signed cache or returning unavailable;
- no feasible candidate by requesting intent relaxation, choosing a declared human fallback, or terminating;
- descriptor drift by invalidating or quarantining the candidate until accepted;
- partial federation by marking source coverage and uncertainty;
- health disagreement by preferring direct verification or conservative status according to policy;
- malicious metadata by validating signatures, schemas, provenance, endpoints, and declared side effects;
- version incompatibility by rejecting the binding or selecting a compatible provider;
- ranking provider failure by using deterministic fallback ranking or returning an explicit degraded decision.

Discovery MUST NOT select a provider that violates a hard constraint merely because it ranks highly on cost or semantic similarity.

## 13.7 Normative Requirements

- Capability identity MUST be separable from provider identity.
- Hard constraints MUST be applied before utility ranking.
- Registry presence MUST NOT be treated as authorization or trust.
- Selection MUST reference an immutable candidate snapshot and descriptor version.
- Rejected candidates SHOULD retain machine-readable reasons.

# 14. Policy and Trust Governance

## 14.1 Purpose

Policy and Trust Governance determines whether an intent, candidate, delegation, or proposed action is admissible and which obligations, approvals, runtime restrictions, and evidence requirements apply. It combines deterministic policy decisions with contextual trust assessment while preserving their distinct semantics.

Policy states what rules apply. Trust evaluates whether available evidence makes a subject acceptable for this context. Authentication supplies identity evidence; authority determines permitted action. None substitutes for the others.

## 14.2 Inputs

Inputs include:

- normalized intent, actor, organization, purpose, authenticated identity claims, preliminary authority or delegation evidence, and any previously issued AuthorityContext being re-evaluated;
- proposed capability, provider, operation, inputs, side effects, and data classes;

- delegation chain, consent records, and approval state;
- policy bundles and external policy-decision responses;
- identity, workload, device, artifact, and environment attestations;
- provider provenance, assurance, health, reliability, and incident history;
- location, time, budget, quota, and runtime-enforcement availability;
- applicable legal, contractual, security, privacy, and operational profiles.

## 14.3 Outputs

Outputs include:

- a GovernanceDecision whose policy result is allow, deny, allow_with_obligations, or approval_required;
- a distinct trust assessment embedded in or referenced by the GovernanceDecision and scoped to subject, capability, context, evidence, and validity interval;
- verified AuthorityContext and, when applicable, a portable DelegationContext;
- explicit obligations, approvals, quotas, runtime restrictions, and evidence requirements;
- policy, trust, consent, and attestation version references;
- denial or escalation reason codes;
- revocation and re-evaluation triggers.

## 14.4 Data Model

```
governance_decision:
  id: gov-441
  intent_id: int-2026-0731-001
  subject: user-42
  capability_id: finance.payment.submit
  provider_id: treasury-mcp-west
  operation: submit_payment
  authority:
    source: enterprise-rbac-v12
    scope: [invoice:8841, payment:create]
    valid_until: 2026-07-31T17:00:00Z
  policy:
    bundle: finance-controls
    version: 8
    decision: approval_required
    reason_code: PAYMENT_ABOVE_AUTONOMOUS_LIMIT
  trust:
    level: high
    evidence: [signed-descriptor, workload-attestation, slo-30d]
    valid_until: 2026-07-31T16:00:00Z
  obligations:
    - reviewer_role: finance-approver
    - four_eyes: true
    - network_egress: treasury-only
    - audit_level: complete
```

## 14.5 Operational Lifecycle

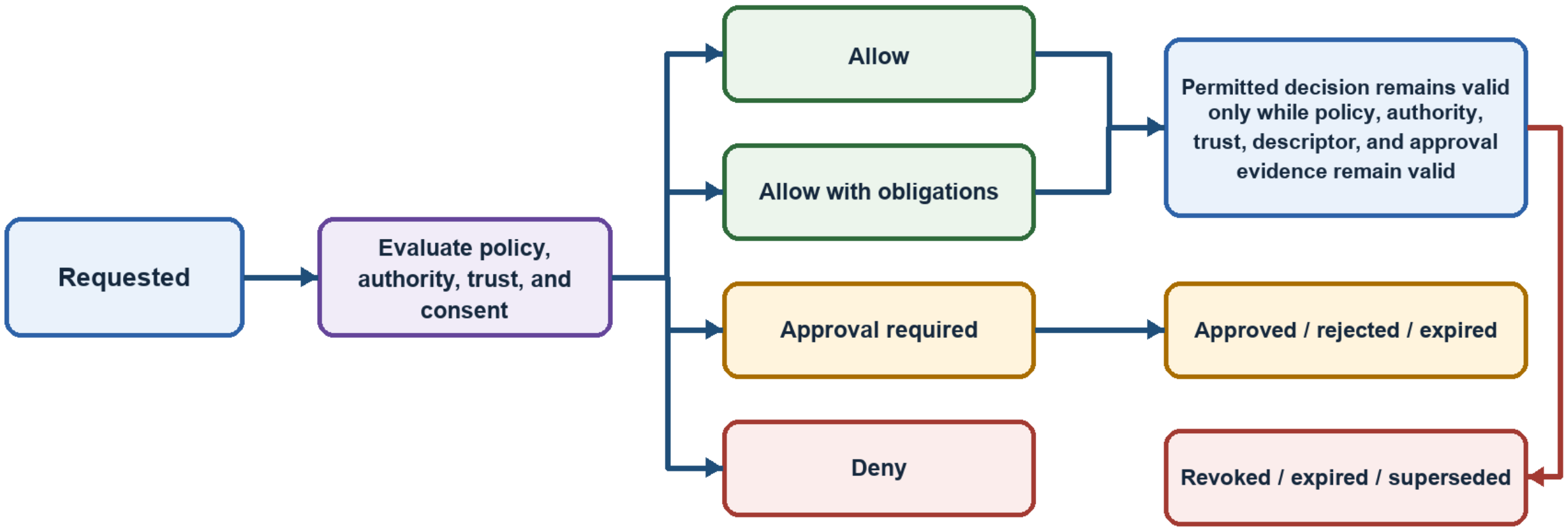

*Figure 7. Policy and trust governance lifecycle.*

Trust assessments and policy decisions have explicit validity. Runtime evidence, incident state, descriptor drift, identity revocation, policy activation, or delegation revocation may invalidate an earlier decision.

## 14.6 Failure Handling

Policy and Trust Governance MUST handle:

- policy provider unavailable by failing closed for actions whose applicable policy cannot be established;
- conflicting policy results by applying declared precedence or escalating rather than arbitrarily choosing allow;
- stale trust evidence by reducing trust, requiring stronger isolation, requesting re-attestation, or denying;
- identity or delegation revocation by invalidating dependent directives and notifying Layer 2;
- approval timeout by expiring the request without execution;
- self-approval where separation of duties is required by rejecting the decision;
- malformed external policy responses by treating them as evaluation failure;
- unavailable enforcement mechanism by denying or selecting a provider/runtime that can satisfy obligations;
- emergency override by requiring explicit break-glass authority, bounded scope, short validity, and enhanced audit.

## 14.7 Policy Adapter Model

The Control Plane SHOULD integrate policy engines through a Policy Adapter rather than mandate one engine. Identity, authority, trust, approval, and policy are separate functions and MUST use their corresponding provider interfaces from Section 21.2. A Policy Adapter request carries the complete policy decision context; its response carries a deterministic result, obligations, reason codes, policy version, and validity. OPA, Cedar, or a custom enterprise policy service may implement this interface. Identity providers and approval systems do not become policy adapters merely because their evidence influences governance.

The Control Plane remains responsible for combining adapter outputs, binding them to AOS objects, applying precedence, and recording the final governance decision.

## 14.8 Normative Requirements

- Authentication MUST NOT be treated as authority.
- Policy decisions MUST be versioned and deterministic for fixed inputs.
- Trust MUST be contextual and evidence-backed.
- Obligations MUST remain attached to delegation and execution.
- Child delegation MUST NOT exceed parent scope or validity.
- Missing mandatory policy or trust evidence MUST NOT silently produce allow.

## 14.9 Policy Validation, Simulation, and Activation

- Before activation, a new or changed policy bundle SHOULD be evaluated in a non-authoritative environment against representative synthetic cases and, where permitted, privacy-governed historical decision and evidence records. Validation SHOULD check schema correctness, deterministic behavior for fixed inputs, conflicts and precedence, unreachable or shadowed rules, obligation enforceability, affected scopes, and expected changes to allow, deny, and approval outcomes. Consequential changes SHOULD support shadow evaluation before enforcement.
- Simulation MUST NOT grant authority or be presented as a guarantee of production safety. Policy activation remains an accountable governance action and SHOULD retain the validated policy digest, policy-engine or adapter version, test-corpus or dataset version, validation results, reviewer or automated approval basis, activation scope, rollout and rollback conditions, and audit reference. A material difference between the simulated and active decision context invalidates the applicability of the simulation result.

# 15. Confidence Management

## 15.1 Purpose

Confidence Management evaluates how strongly current evidence supports a proposed interpretation, selection, plan, action, or result and converts that evidence into an operational control action. Confidence is not identical to a model probability or a generic trust score.

## 15.2 Inputs

Inputs may include:

- intent clarity and unresolved assumptions;
- context coverage, provenance, freshness, and data quality;

- model calibration and evaluator results;
- capability and provider trust, health, and historical reliability;
- policy certainty and obligation satisfaction;
- plan validity, runtime state, and verification evidence;
- tool and API output validation;
- temporal freshness, contradiction, and anomaly indicators;
- causal reconstruction status, temporal-ordering safety, contradictions, missing evidence, uncertainty bounds, and the versions of the assessment algorithm, topology, clock model, and configuration;
- task-specific impact and risk class;
- human feedback and observed outcomes.

## 15.3 Outputs

Outputs include:

- a multidimensional ConfidenceRecord;
- calibrated component values and uncertainty ranges where available;
- evidence and evaluator references;
- thresholds and profile versions;
- an action: proceed, proceed_with_warning, retry, revise, fallback, request_approval, suspend, or terminate;
- required additional evidence or verification;
- calibration and drift observations.

## 15.4 Data Model

```
confidence:
  id: conf-118
  subject_type: planned_action
  subject_id: step-submit-payment
  profile: finance-payment-v3
  components:
    intent_clarity: 0.96
    context_adequacy: 0.91
    data_quality: 0.94
    provider_evidence: 0.92
    policy_certainty: 1.00
    runtime_validation: 0.88
    temporal_freshness: 0.97
  aggregate: 0.93
  risk: high
  threshold:
    proceed: 0.97
    approval: 0.85
  action: request_approval
  reasons: [high-impact action, below autonomous threshold]
  evidence_refs: [eval-87, vendor-match-31, policy-gov-441]
```

An aggregate MAY be used for routing, but component evidence MUST remain available so weak dimensions are not hidden.

A causal-evidence score or level MUST identify whether it is a calibrated probability. Deterministic structural, temporal, evidence-quality, and integrity indicators MUST NOT be presented as calibrated probabilities unless supported by an explicit calibration method and validation dataset.

## 15.5 Operational Lifecycle

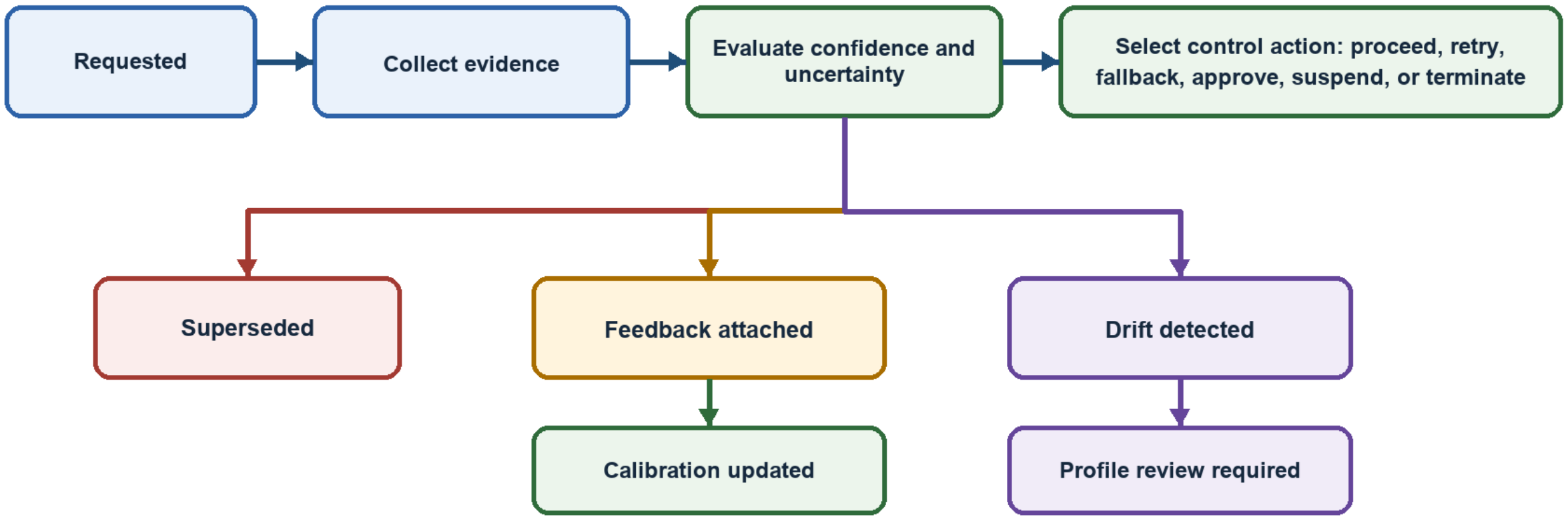

*Figure 8. Confidence evaluation, feedback, calibration, and drift lifecycle.*

Confidence is evaluated at multiple checkpoints: after normalization, after selection, before side effects, after significant runtime deviations, and after result verification. Each evaluation is a new record linked to prior records.

## 15.6 Failure Handling

Confidence Management MUST handle:

- missing evidence by representing uncertainty and applying task-specific conservative action;
- evaluator unavailable by using an approved deterministic fallback or escalating;
- conflicting evaluators by retaining disagreement and applying declared aggregation rules;
- stale calibration by lowering autonomous authority or requiring review;
- suspected correlated evidence by avoiding naive independent aggregation;
- adversarial or self-reported evidence by applying provenance and trust requirements;
- score manipulation by protecting evaluator configuration and recording versions;
- drift by triggering profile review, candidate exclusion, or runtime circuit breaking according to policy.

## 15.7 Normative Requirements

- Confidence MUST be tied to a subject, task profile, evidence set, and time.
- Confidence MUST drive an explicit action rather than exist only as a dashboard metric.
- High-impact thresholds MUST be stricter than low-impact thresholds unless policy states otherwise.
- Missing evidence MUST NOT be encoded as certainty.
- Feedback and observed outcomes SHOULD support calibration and drift detection.

# 16. Orchestration Guidance

## 16.1 Purpose

Orchestration Guidance translates an authorized intent into a bounded, reviewable plan and an execution directive that Layer 2 can realize. It decides the required sequence, dependencies, candidate bindings, checkpoints, failure actions, and obligations at a semantic level. It does not execute the plan.

## 16.2 Inputs

Inputs include:

- normalized intent and success criteria;
- selected capabilities and feasible provider alternatives;
- governance decisions, approvals, obligations, and delegation limits;
- confidence actions and required verification;
- runtime capability summaries and locality constraints;
- budgets, deadlines, concurrency limits, and recovery policy;
- prior execution evidence for retry, fallback, or revision.

## 16.3 Outputs

Outputs include:

- an OrchestrationPlan containing bounded steps and dependencies;
- required capability contract for each step;
- selected or deferred provider bindings;
- input and output schemas and data-classification propagation;
- checkpoints, approval gates, validation steps, and compensation guidance;
- retry, fallback, escalation, and termination limits;
- an AuthorizedExecutionDirective referencing all controlling versions;
- a plan digest and validity interval.

## 16.4 Data Model

```
plan:
  id: plan-8841-v2
  intent_id: int-2026-0731-001
  steps:
    - id: extract
      capability: finance.invoice.extract
      side_effect: none
    - id: verify_vendor
      depends_on: [extract]
      capability: finance.vendor.verify
      side_effect: none
    - id: assess_risk
      depends_on: [extract, verify_vendor]
      capability: finance.payment.risk_assess
      side_effect: none
    - id: submit_payment
      depends_on: [verify_vendor, assess_risk]
      capability: finance.payment.submit
      side_effect: financial
      approval_ref: approval-finance-19
      obligations: [four-eyes, treasury-only-egress, complete-audit]
  failure_policy:
    max_attempts_per_step: 2
    fallback_on: [provider_unavailable, validation_failed]
    terminate_on: [policy_denied, authority_revoked]
```

## 16.5 Operational Lifecycle

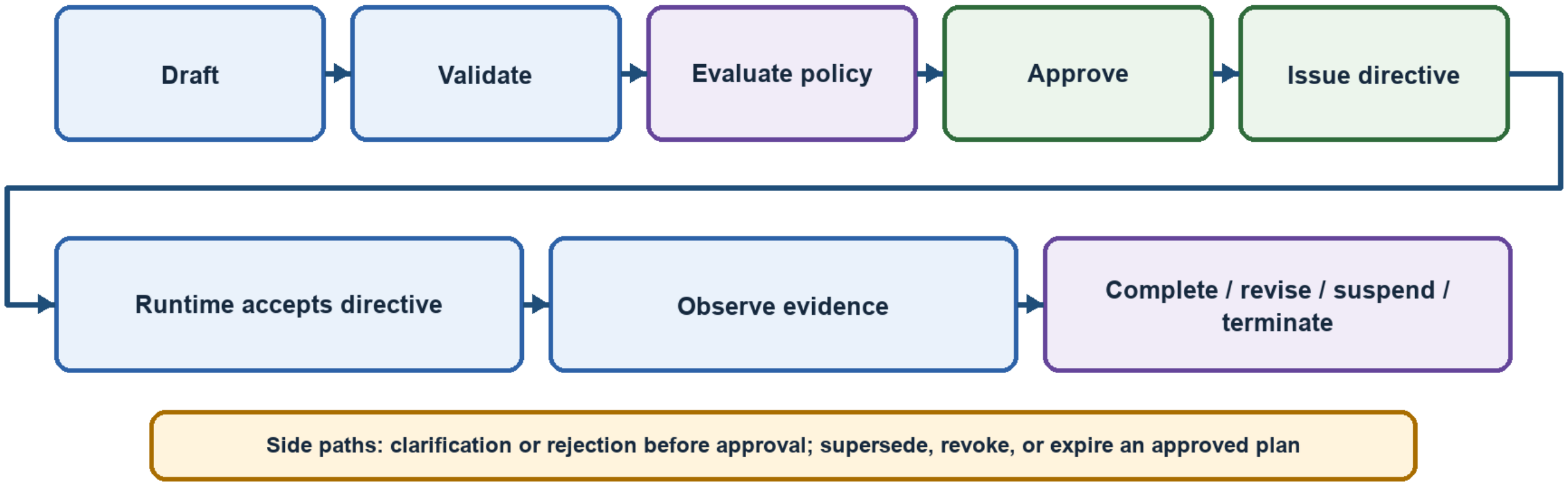

*Figure 9. Orchestration guidance and immutable-directive tracking lifecycle.*

Layer 2 owns execution state after directive acceptance. Layer 1 retains the plan, the immutable issued directive, and an append-only lifecycle projection keyed by directive identifier. Acceptance, revocation, expiry, execution, verification, and completion status update the lifecycle projection and evidence history; they do not mutate the issued directive payload. A changed authorization requires a new directive version.

## 16.6 Failure Handling

Orchestration Guidance MUST handle:

- planner or reasoning provider unavailable by using deterministic templates, a fallback planner, or requesting human planning;
- invalid or unbounded plan by schema rejection and bounded regeneration;
- undeclared capability or operation by rejecting the plan;
- cyclic dependencies unless explicitly supported and bounded;
- changed policy, trust, or descriptor by invalidating affected steps;
- runtime rejection because enforcement is unavailable by re-selecting an eligible runtime or terminating;
- partial execution by using evidence-aware continuation, compensation, or escalation rather than replaying blindly;
- changed inputs after approval by requiring approval re-binding when the change is authorization-significant;

## 16.7 Non-Execution Boundary

The Control Plane may issue directives, cancel or revoke them, and interpret runtime events. It MUST NOT:

- claim a step started without Layer 2 acknowledgment;
- directly execute the tool call as a hidden shortcut;
- update external business state as part of plan construction;
- manage worker leases or queue ownership;
- silently convert guidance into execution without an attributable runtime boundary.

## 16.8 Normative Requirements

- Plans MUST be bounded, versioned, reviewable, and linked to intent.
- A plan MUST NOT be treated as authorization by itself.
- Every side-effecting step MUST declare its expected effect and approval requirements.
- Authorization-significant plan changes after authorization MUST trigger re-evaluation.
- The directive MUST contain or reference enforceable obligations and evidence requirements.

# 17. Auditability

## 17.1 Purpose

Auditability provides durable, attributable, and reconstructable evidence of control and execution decisions. It answers who or what requested an action, which authority and policy permitted it, which capability and provider were selected, what evidence was considered, what changed, and what outcome occurred. Layer 1 owns the semantic decision to create or accept evidence; a replaceable Layer 3 audit sink owns durable append, retention, WORM controls, indexing, and export. Storage success alone does not establish semantic completeness.

Auditability is a semantic property, not merely log collection.

## 17.2 Inputs

Inputs include:

- lifecycle events from every Control Plane component;
- authenticated actor and service identities;
- intent, authority, policy, trust, confidence, plan, and directive references;
- runtime events, tool/model/API calls, memory access, delegation, and side-effect receipts;
- provider, descriptor, artifact, and configuration versions;
- human approval and administrative change records;
- trace and telemetry references;
- causal assessment identifiers, supported and rejected causal claims, uncertainty and ambiguity findings, algorithm and configuration versions, clock models, topology versions, and input, graph, and output digests;
- retention, classification, integrity, and export obligations.

## 17.3 Outputs

Outputs include:

- append-only SemanticAuditEvents;
- AuditAdmissionReceipts for pre-effect events, binding durable admission to the effect and controlling directive;
- evidence bundles for a decision, execution, incident, or compliance period;
- lineage and causal edges;
- content and manifest digests;

- export records for SIEM, governance, legal, or assurance systems;
- completeness and integrity status;
- retention, legal-hold, and disposition records.

## 17.4 Data Model

```
audit_event:
  id: evt-991
  event_type: capability.invocation.authorized
  occurred_at: 2026-07-31T15:04:12.144Z
  recorded_at: 2026-07-31T15:04:12.201Z
  tenant_id: acme
  actor: user-42
  intent_id: int-2026-0731-001
  directive_id: dir-8841-2
  execution_id: exec-8841
  effect_id: effect-payment-8841
  capability_id: finance.payment.submit
  provider_id: treasury-mcp-west
  operation: submit_payment
  outcome: approval_required
  policy_ref: finance-controls@8
  authority_ref: auth-771
  confidence_ref: conf-118
  delegation_ref: del-19
  trace_id: 4bf92f3577b34da6a3ce929d0e0e4736
  input_digest: sha256:...
  previous_event_digest: sha256:...
  classification: confidential
```

Audit payloads SHOULD minimize sensitive content and prefer digests or governed references where full content is not required.

## 17.5 Operational Lifecycle

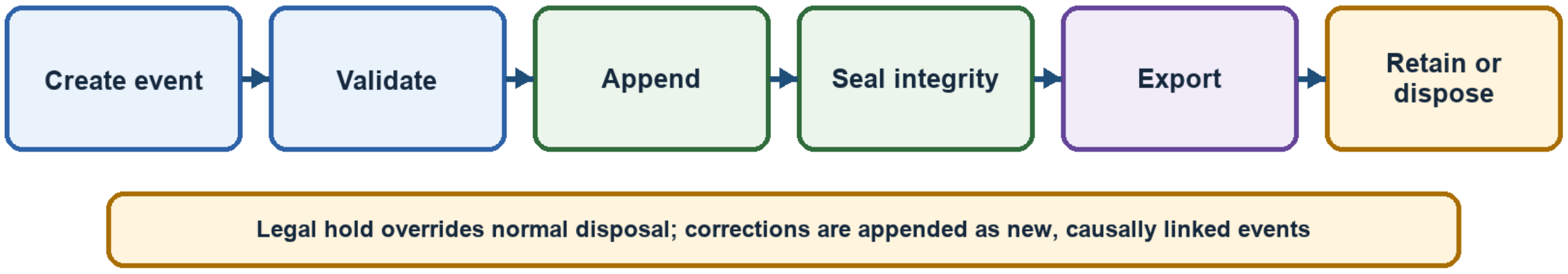

*Figure 10. Semantic audit event lifecycle.*

Corrections MUST be appended as new events that reference the superseded record. Existing records MUST NOT be silently modified.

## 17.6 Failure Handling

Auditability MUST handle:

- audit sink unavailable by durable local buffering with bounded capacity and explicit health;
- integrity verification failure by quarantining affected evidence and raising an incident;
- storage exhaustion by applying backpressure and risk-based fail behavior;
- duplicate events through stable event identifiers and idempotent append;
- out-of-order arrival through causal references and recorded_at versus occurred_at distinction;
- privacy conflicts through minimization, tokenization, retention policy, and governed subject requests;
- export failure through retry and export checkpoint state;
- administrator tampering risk through external WORM, SIEM, signed checkpoints, or independent custody for high-assurance profiles.

Before any high-impact or non-idempotent consequential side effect, the runtime MUST durably admit a pre-effect SemanticAuditEvent, effect identifier, and controlling directive reference to the required audit sink or to a profile-approved durable local journal within the declared evidence-loss bound. The sink or journal MUST return an AuditAdmissionReceipt that binds the audit-event digest, effect identifier, directive identifier and version, sink or journal identity, admission sequence, recorded-at time, and integrity metadata. Layer 2 MUST retain the receipt with the invocation evidence. If durable admission and its receipt cannot be guaranteed, the action MUST fail closed before provider invocation. After invocation, outcome evidence and side-effect receipts MUST be durably appended or buffered within the same declared bound. If the external outcome is unknown, the execution enters suspended or manual_reconciliation and MUST NOT be blindly retried. A health check of the audit service without durable admission is not sufficient.

## 17.7 Normative Requirements

- Audit events MUST be attributable, version-aware, and causally linkable.
- Required evidence MUST NOT depend solely on sampled telemetry.
- Corrections and deletions MUST be governed and recorded.
- Audit access MUST itself be audited.
- An implementation MUST state its tamper-evidence and administrator-threat assumptions.

# 18. Observability

## 18.1 Purpose

Observability provides the operational signals needed to understand, diagnose, and control the distributed system. It correlates traces, metrics, logs, profiles, health, usage, and events across intents, delegations, model calls, tool calls, runtime workers, system services, and infrastructure. Observability signals may be sampled or aggregated according to profile; mandatory audit evidence may not be inferred solely from sampled telemetry.

Observability supports online operation; auditability supports accountable reconstruction. They may share signal pipelines but have different completeness, retention, and access requirements.

## 18.2 Inputs

Inputs include:

- Control Plane decision spans and component health;
- Layer 2 workflow, queue, worker, adapter, model, tool, API, memory, and delegation telemetry;
- Layer 3 service health, rate limits, latency, errors, saturation, and security signals;
- Layer 4 capacity, accelerator, storage, network, power, and hardware health signals;
- trace context, baggage, intent, execution, delegation, tenant, capability, and provider identifiers;
- telemetry policy, sampling, redaction, budget, and export configuration.

## 18.3 Outputs

Outputs include:

- TelemetryObligations attached to directives;
- correlated traces and spans;
- service and control metrics;
- structured logs and semantic events;
- health, saturation, latency, error, and cost indicators;
- alerts and incident triggers;
- usage and token or cost measurements;
- causal reconstruction, timestamp-safety, contradiction, missing-evidence, uncertainty, and evidence-quality assessments;
- operational feedback used by selection, confidence, and recovery.

## 18.4 Data Model

```
telemetry_obligation:
  profile: full-agentic-lineage-v2
  required_attributes:
    - aos.intent.id
    - aos.execution.id
    - aos.delegation.id
    - aos.capability.id
    - aos.provider.id
    - aos.policy.version
  required_signals: [trace, metrics, semantic-events, usage]
  sampling:
    normal: parent-based
    side_effecting: always
    error: always
  redaction_profile: confidential-finance
  export_targets: [regional-otel-collector, security-siem]
```

## 18.5 Operational Lifecycle

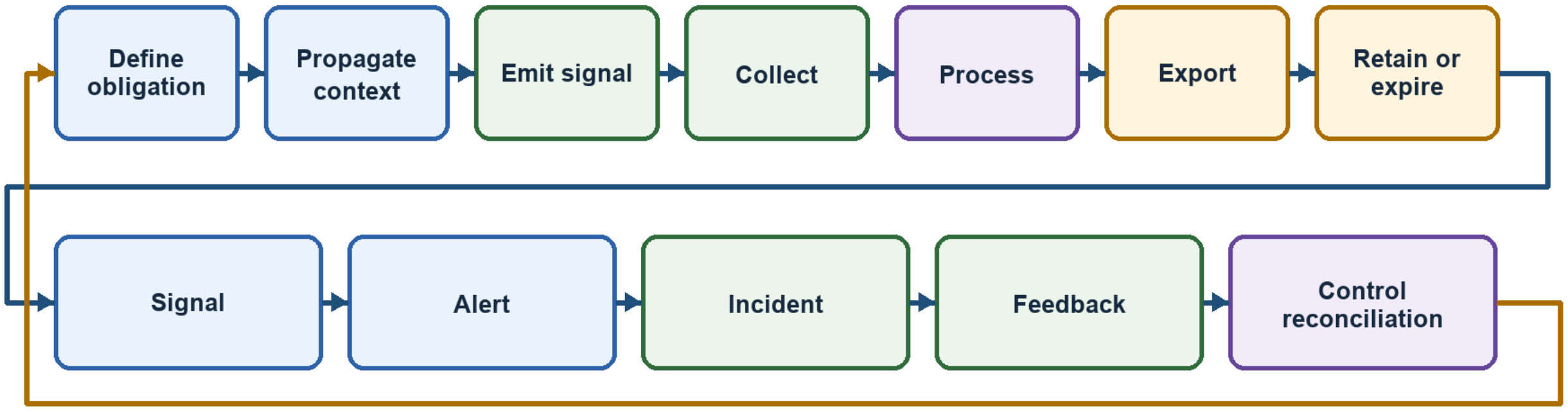

*Figure 11. Observability obligation, signal, incident, and feedback lifecycle.*

Trace context SHOULD follow W3C Trace Context [9]. Telemetry signal semantics SHOULD align with OpenTelemetry where practical [8], while preserving AOS-specific intent and delegation attributes.

Causal-trace validation methods MAY evaluate correlated telemetry for temporal consistency, causal contradictions, missing evidence, and ordering ambiguity. TempoTrace [38] is an informative example of an uncertainty-aware method that combines physical-time evidence with logical causal context. Its assessments MAY inform Confidence Management and recovery, but MUST NOT independently authorize an action or replace trace propagation, policy evaluation, or semantic audit evidence.

## 18.6 Failure Handling

Observability MUST handle:

- collector unavailable by bounded buffering, fallback export, or declared telemetry loss;
- high-cardinality overload by controlled aggregation without dropping required audit identifiers;
- sampling gaps by preserving always-on signals for side effects, errors, and policy decisions;
- sensitive-data leakage by schema-level redaction and classification-aware exporters;
- clock skew by preserving causal context and source timestamps;
- duplicate or delayed telemetry by stable identifiers and processing semantics;
- telemetry backpressure by preventing signal pipelines from destabilizing critical execution;
- cross-tenant leakage by tenant-aware collection, authorization, storage, and query controls.

## 18.7 Normative Requirements

- Every directive MUST carry a telemetry profile or an explicit none-permitted declaration.
- Consequential calls MUST propagate intent, execution, delegation, capability, and trace identifiers.
- Usage accounting MUST identify the measured capability, operation, principal or tenant scope, provider, unit, and estimate versus exact status.
- Telemetry failure MUST be visible and MUST influence confidence when required evidence is missing.
- Observability data MUST be access-controlled according to its classifications.

# 19. Control Plane Decision Lifecycle

## 19.1 Canonical Lifecycle

The Control Plane MUST expose an append-only, versioned transition history for each intent. Monotonic means that transition_sequence and state_version only increase and prior transitions are never rewritten; it does not prohibit retry, fallback, replanning, or reconciliation loops.

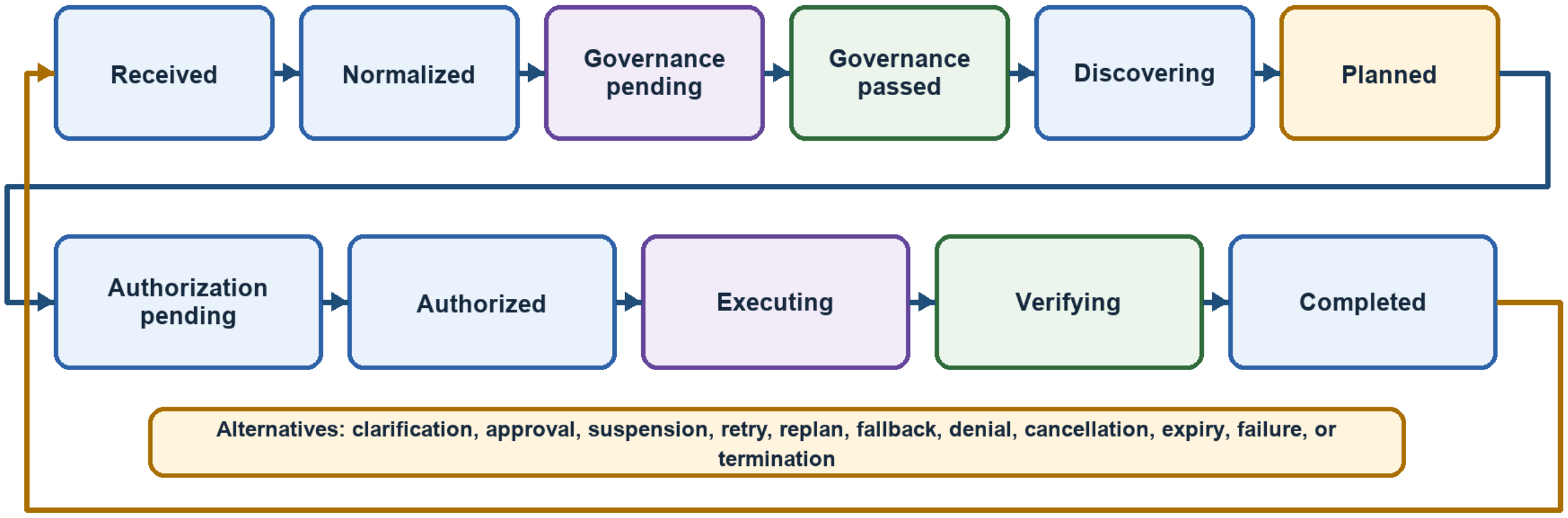

*Figure 12. Canonical intent decision lifecycle and alternative control outcomes.*

governance_passed records preliminary admissibility before broad discovery. authorized has one meaning: the exact planned action has passed final governance, confidence, and approval checks and an AuthorizedExecutionDirective has been issued. approval_pending is a specialization of authorization_pending.

Each transition MUST record transition_sequence, state_version, attempt_id, plan_revision, directive_version where applicable, actor, cause, prior and new state, timestamp, causal context, and evidence references. Terminal states are absorbing. Implementations MUST reject illegal, duplicate-with-conflict, or stale-version transitions.

AOS-0001 Table 17 defines AUTHORIZED as a pre-discovery state meaning that authority and policy permit discovery and planning; this specification renames that state governance_passed and reassigns authorized to mean that an AuthorizedExecutionDirective has been issued. Final action authorization is represented by the accepted directive and its controlling evidence.

## 19.2 Receive and Normalize

The Control Plane authenticates the source, establishes tenant context, the authenticated principal, and preliminary authority or delegation inputs, deduplicates the submission, preserves the original objective, and normalizes it. No capability execution occurs during this stage. Material ambiguity results in clarification_required.

## 19.3 Preliminary Governance

Before broad discovery, the Control Plane evaluates whether the objective itself is prohibited, outside authority, expired, or missing required consent. Preliminary governance MAY also constrain registry domains, providers, regions, and data access.

## 19.4 Discover, Filter, and Rank

Discovery produces an immutable candidate snapshot. Policy and trust eliminate infeasible candidates. Ranking compares only feasible candidates. The SelectionDecision records both the chosen provider and rejected alternatives relevant to audit or fallback.

## 19.5 Plan and Validate

Orchestration Guidance creates a bounded plan. The Control Plane validates schemas, dependencies, side effects, budgets, delegation, and available enforcement. A plan that introduces a new consequential action or another authorization-significant change returns to governance.

## 19.6 Confidence and Approval

Confidence Management evaluates evidence at the planned-action boundary. Policy and confidence jointly determine whether the action may proceed autonomously, requires stronger verification, must fall back, or requires human approval. Approval MUST bind to the exact action, resolved inputs or their digest, amount or impact bounds, directive version, and the authorized ProviderBinding or explicit substitution set. A provider change within a substitution set that the approval explicitly covers does not invalidate approval solely because provider identity changed; a provider change outside that set is authorization-significant and requires re-approval.

## 19.7 Directive Issuance

The AuthorizedExecutionDirective payload is immutable. Changes to authorization-significant content require a new directive version. Offer, acceptance, revocation, expiry, and observed execution or verification status are recorded in append-only lifecycle transitions keyed by directive identifier; those transitions do not mutate the directive payload. It contains or references:

- intent, plan, actor, authority, and delegation;
- selected capabilities and authorized ProviderBindings or explicit provider substitution sets;
- permitted operations and input digests or schemas;
- authorization-significant fields and declared substitution semantics;
- obligations, budgets, deadlines, regions, and runtime constraints;
- policy, trust, confidence, approval, and descriptor versions;
- telemetry and audit requirements;
- retry, fallback, cancellation, and expiry semantics.

Layer 2 acknowledges acceptance or returns a structured rejection explaining which obligation cannot be enforced.

## 19.8 Observe and Reconcile

Layer 1 consumes runtime events without taking ownership of runtime workflow state. Reconciliation checks whether:

- execution remains within authority and policy;
- selected providers and descriptors remain valid;
- budgets and deadlines remain available;
- required telemetry and audit evidence are arriving;
- confidence assumptions remain supported;
- actual side effects match the directive;
- success criteria are met.

Reconciliation may issue continue, suspend, cancel, revise, fallback, approval_required, or terminate decisions.

## 19.9 Completion

Completion requires Layer 2 result evidence and Layer 1 verification against success criteria. A transport-level success or model response is not sufficient. The final record states completed, partially_completed, not_completed, or completed_with_residual_risk and includes result, confidence, cost, evidence, and unresolved obligations.

# 20. Canonical Control Plane Data Model

## 20.1 Design Principles

Canonical objects are logical contracts, not mandatory JSON field spellings. Protocol specifications MAY define concrete serialization. Every object MUST carry a schema version, stable identifier, tenant or authority domain, creation or issuance metadata, integrity metadata where required, and an extension mechanism that does not override core semantics. State-bearing objects MUST carry lifecycle status and state version. Immutable objects MUST be superseded by a new version rather than updated in place; mutable administrative resources additionally carry updated_at and revision metadata.

## 20.2 Object Inventory

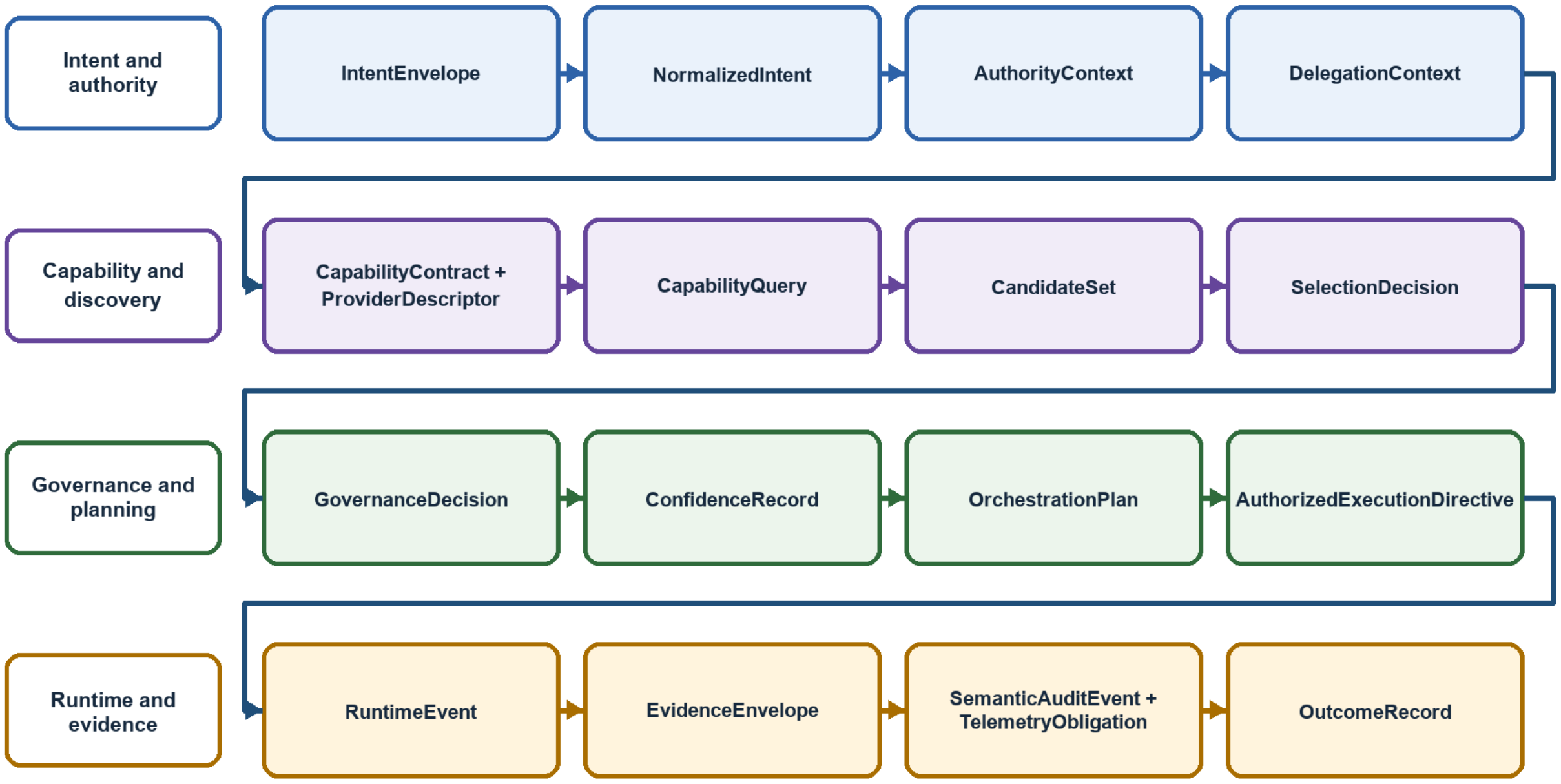

*Figure 13. Principal canonical control object relationships across intent, discovery, governance, runtime, and evidence stages.*

ProviderBinding is produced by Capability Discovery from a SelectionDecision and is referenced by the AuthorizedExecutionDirective. It is omitted from Figure 13 only for visual readability; Table 5 defines it normatively.

*Table 5. Object Inventory.*

| Object | Owner | Purpose | Immutable elements |
| --- | --- | --- | --- |
| IntentEnvelope | Intent Management | Preserve source objective and submission context | Original objective, source, initial digest |
| NormalizedIntent | Intent Management | Structured goal, constraints, assumptions, and success criteria | Each published interpretation version |
| AuthorityContext | Policy and Trust | Effective authority, purpose, consent, validity, and source | Issued scope and authority roots |
| DelegationContext | Policy and Trust | Portable attenuated authority chain and revocation context | Parent reference, attenuation, issuer, and validity |
| CapabilityContract | Capability owner | Provider-independent semantic and assurance contract | Capability identity and contract version |
| ProviderDescriptor | Provider | Concrete implementation, endpoint, protocol, region, health, and provenance | Provider identity, descriptor version, and digest |
| ProviderBinding | Capability Discovery | Selected capability-to-provider binding or explicit substitution set; execution authority is conferred only by an active directive | Capability contract version, descriptor or provider set, hard constraints, substitution rule, binding version, and digest |
| CapabilityQuery | Discovery | Required semantic, operational, and assurance contract | Query version used for candidate snapshot |

| Object | Owner | Purpose | Immutable elements |
|---|---|---|---|
| CandidateSet | Discovery | Feasible and rejected provider snapshot | Membership, reasons, and evidence versions |
| SelectionDecision | Discovery | Chosen provider binding and rejected alternatives | Candidate snapshot, scoring profile, and decision inputs |
| GovernanceDecision | Policy and Trust | Policy, trust, authority, consent, approval, and obligations | Decision inputs, provider versions, and result |
| ConfidenceRecord | Confidence Management | Evidence vector, uncertainty, and control action | Evaluation profile and evidence references |
| OrchestrationPlan | Orchestration Guidance | Bounded semantic decomposition | Approved plan version |
| AuthorizedExecutionDirective | Orchestration Guidance | Runtime authorization and obligation contract | Entire issued directive |
| RuntimeEvent | Layer 2 | Actual execution state, usage, and evidence | Event payload, sequence, and causal context |
| EvidenceEnvelope | Producing layer | Portable provenance, integrity, and evidence binding | Subject, digest, provenance links, and signature metadata |
| SemanticAuditEvent | Auditability | Accountable decision and action history | Appended event content and causal references |
| AuditAdmissionReceipt | Producing audit sink or approved journal | Prove durable pre-effect admission before consequential provider invocation | Audit-event digest, effect identifier, directive identifier and version, sink or journal identity, admission sequence, recorded-at time, and integrity metadata |
| TelemetryObligation | Observability | Required signals, attributes, sampling, retention, and export | Directive-bound profile version |
| OutcomeRecord | Layer 1 verification | Success, residual risk, cost, and supporting evidence | Finalized outcome version |

## 20.3 Common Metadata

Canonical objects SHOULD include:

```
metadata:
  schema: aos.object/v1
  id: globally-unique-id
  tenant_id: authority-domain
  version: 3
  state_version: 3
  created_at: 2026-07-31T15:00:00Z
  issued_at: 2026-07-31T15:05:00Z
  created_by: subject-id
  correlation_id: customer-request-8841
  trace_id: 4bf92f3577b34da6a3ce929d0e0e4736
  parent_id: prior-or-parent-object
  content_digest: sha256:...
  classification: confidential
  extensions: {}
```

## 20.4 Versioning

Objects MUST distinguish schema version, semantic contract version, provider implementation version, and record revision. Backward-compatible additions may preserve a contract version. Changes to meaning, required fields, side effects, or authorization semantics require a new contract version.

## 20.5 References and Content

Large or sensitive content SHOULD be stored in governed external services and referenced by immutable or versioned handles. A reference MUST include enough provenance, classification, and digest information to detect substitution. Secret values MUST NOT appear in canonical objects; only secret references or workload-identity requirements are permitted.

# 21. Interfaces and Protocol Semantics

## 21.1 Northbound Intent Interface

The northbound interface accepts objectives from humans, applications, monitoring systems, and other agents. It MUST support authenticated identity, tenant context, idempotency, original content preservation, constraints, success criteria, context references, and asynchronous status retrieval.

The interface MAY accept natural language, but a conforming implementation MUST expose the normalized interpretation for review or machine consumption.

## 21.2 Control Plane Provider Interfaces

Layer 1 SHOULD integrate external systems through provider interfaces:

- Identity Adapter: verifies identity and returns claims and assurance context.
- Authority Adapter: resolves roles, permissions, purpose, consent, and delegation.
- Policy Adapter: returns deterministic decision, obligations, reason, version, and validity.
- Trust Adapter: returns evidence-backed contextual assessment.
- Registry Adapter: searches and retrieves versioned capability descriptors.
- Evaluator Adapter: evaluates semantics, grounding, safety, or task correctness.
- Causal Evidence Adapter: returns versioned causal claims, temporal-ordering safety, uncertainty, contradictions, missing evidence, evidence-quality indicators, and reproducibility pins.
- Approval Adapter: requests and records accountable human or organizational decisions.
- Audit Export Adapter: sends evidence to independent retention or SIEM systems.
- Telemetry Adapter: exports traces, metrics, logs, events, and usage.

Adapters MUST fail explicitly and MUST NOT invent allow decisions when providers are unavailable.

## 21.3 Control Plane Interface to Layer 2

The southbound Control Plane Interface consists of directive, lifecycle-control, and feedback operations. At minimum it supports:

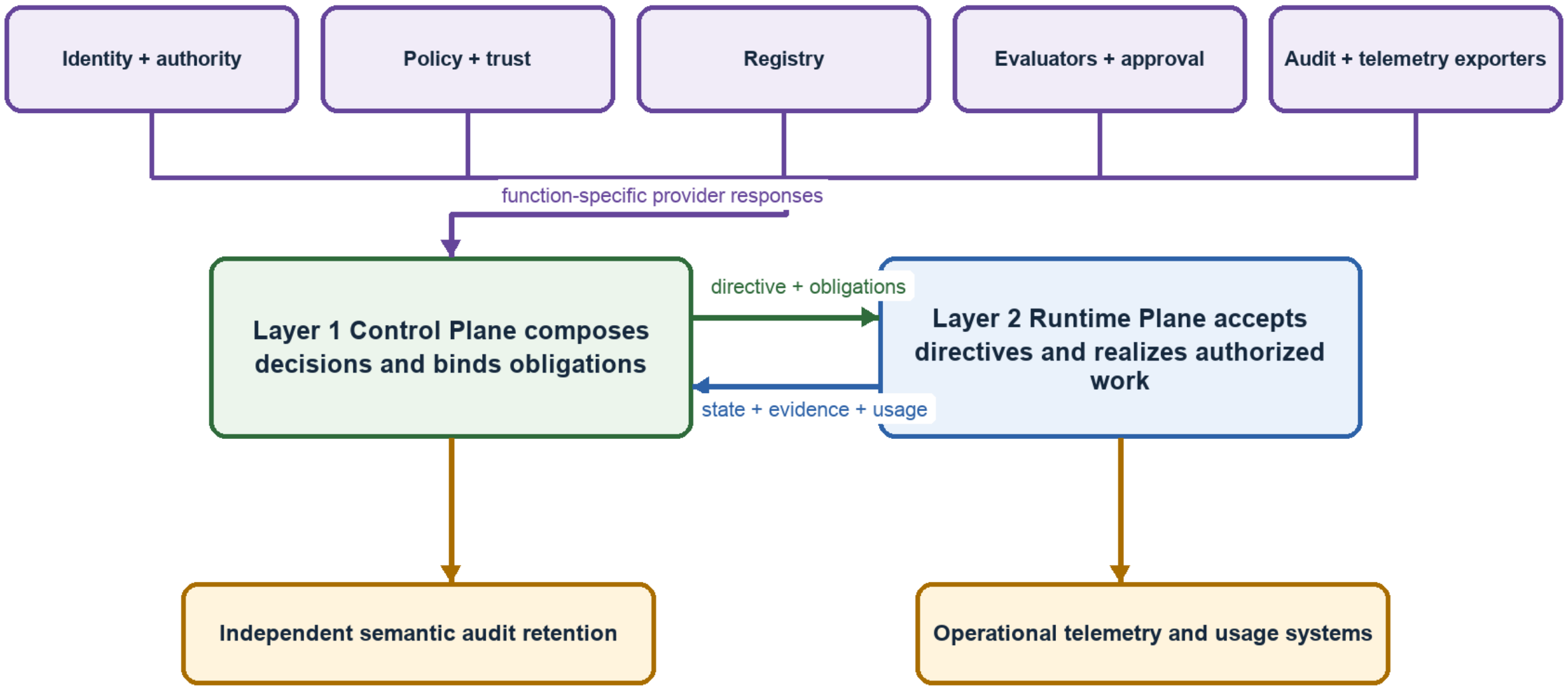

*Figure 14. Function-specific provider interfaces and the governed Layer 1 to Layer 2 contract.*

- submit or offer AuthorizedExecutionDirective;
- acknowledge, accept, or reject directive;
- suspend, resume, cancel, or revoke execution authority;
- report runtime state, checkpoint, usage, and health;
- emit model, tool, API, memory, delegation, and side-effect evidence;
- return result and verification artifacts;
- request re-authorization for deviation, new action, or expired authority.

The interface MAY bind to HTTP, messaging, streams, local IPC, or another protocol. Protocol choice does not change the semantic contract.

## 21.4 Idempotency and Concurrency

Every mutating operation MUST support a stable request or command identifier. Implementations MUST define deduplication scope and retention. Updates to versioned control objects SHOULD use optimistic concurrency or another mechanism that rejects stale writers. Approval, revocation, quota consumption, and directive acceptance require atomic state transitions.

## 21.5 Error Contract

Errors MUST be machine-readable and distinguish:

- authentication_failed;
- authority_denied;
- policy_denied;
- approval_required;
- trust_insufficient;
- confidence_insufficient;
- no_feasible_capability;
- descriptor_changed;
- dependency_unavailable;
- enforcement_unavailable;
- invalid_transition;
- stale_version;
- quota_or_budget_exceeded;
- deadline_expired;
- audit_unavailable;
- internal_error.

An error includes a stable code, human explanation, retryability, controlling object references, and trace or audit identifiers. Internal provider details MUST be redacted according to role.

## 21.6 Protocol Bindings

MCP may bind tool and context operations [6]. A2A may bind remote agent interaction [7]. OpenAPI and HTTP may bind enterprise services. CloudEvents may bind semantic event transport [27]. OpenTelemetry and W3C Trace Context may bind telemetry propagation [8, 9]. These protocols are complementary. No single protocol defines the full Control Plane.

## 21.7 Compatibility

Control and runtime components MUST negotiate supported schema and interface versions. A newer producer MUST NOT assume that an older consumer understands added obligations. Unknown mandatory fields or obligation types require rejection. Unknown optional extensions may be ignored only if the extension declares that behavior safe.

## 21.8 Canonical Obligation Contract

Protocol bindings interoperate only when mandatory obligations preserve meaning. An obligation MUST identify its type and schema version, issuer, subject, parameters, enforcement target, criticality, validity, required evidence, and failure action. A consumer that cannot understand or enforce a mandatory obligation MUST reject the directive before capability invocation.

Canonical obligation families include:

- authority, delegation, consent, purpose, approval, and separation of duties;
- side-effect classification, idempotency, retry, compensation, and reconciliation;
- data classification, minimization, residency, retention, disclosure, and deletion;
- runtime isolation, network egress, credential handling, locality, and attestation;
- budget, quota, token, cost, rate, deadline, and concurrency limits;
- audit evidence, telemetry, provenance, integrity, completeness, and export;
- fallback, suspension, revocation, expiry, and human-review behavior.

```
obligation:
  schema_version: aos.obligation/v1
  obligation_id: obl-8841-egress
  type: network.egress.allowlist
  issuer_ref: governance-decision/gov-441
  subject_ref: directive/dir-8841-2
```

```
enforcement_target: runtime_connector
criticality: mandatory
parameters: {destinations: [treasury.example]}
valid_until: 2026-07-31T15:20:00Z
evidence_requirement: applied_network_policy_receipt
failure_action: deny
```

## 21.9 Governed Streaming Contract

An AuthorizedExecutionDirective MAY authorize a bounded streaming envelope. The envelope MUST identify the stream, permitted provider and operation, content or data classification, side-effect class, validity, maximum duration, volume and cost where applicable, checkpoint and release conditions, evidence requirements, and revocation behavior. Layer 2 MAY continue within that envelope without a complete Layer 1 round trip for every token or chunk.

Layer 2 MUST pause and request re-authorization before a change in provider, operation, data classification, side-effect class, risk, obligation, scope, or validity crosses the envelope. Per-token or per-chunk instrumentation MAY be used, but governance checkpoints SHOULD align with semantic risk, release, and side-effect boundaries. Restricted content MUST NOT be released and consequential side effects MUST NOT be performed speculatively. The runtime MUST support pause, cancellation, revocation, bounded buffering, segment correlation, and evidence linking each released segment or action to its authorizing directive.

# 22. Security, Privacy, and Authority

## 22.1 Security Objective

The Control Plane MUST prevent legitimate identities and capable runtimes from performing actions outside authorized purpose, scope, policy, or evidence requirements. This is broader than authenticating API calls.

## 22.2 Principal and Workload Identity

Human, service, runtime, agent, and device identities SHOULD be verified through established enterprise or workload-identity systems. Layer 1 consumes identity evidence and maps it into AuthorityContext. AOS SHOULD integrate with OIDC, OAuth, SPIFFE, certificates, or platform workload identity rather than become a new identity provider [17, 28, 29].

## 22.3 Authority and Delegation

Authority is scoped by action, resource, data, purpose, location, budget, time, and delegation. Every delegation creates a child scope that is no broader than its parent. Revocation MUST propagate to dependent directives and runtimes within the profile's declared bound.

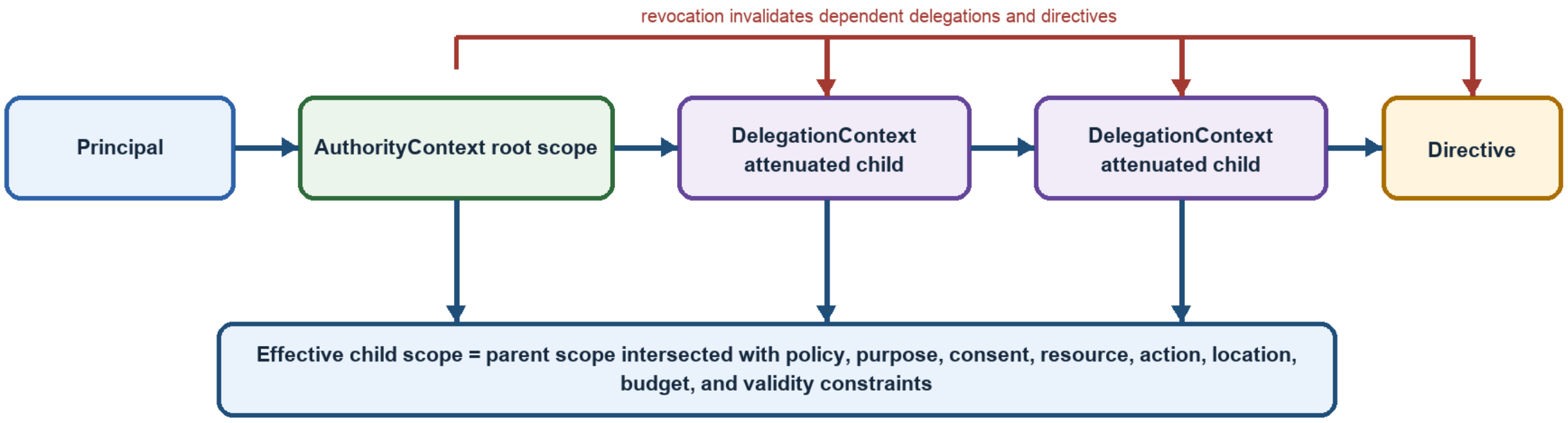

*Figure 15. Attenuated authority, delegation, directive binding, and revocation propagation.*

## 22.4 Tenant and Administrative Isolation

Tenant identity MUST be derived from authenticated context, not trusted from an unverified header. Data repositories, caches, audit queries, metrics, capability visibility, runtime pools, and secret references MUST enforce tenant boundaries. Platform administrators SHOULD NOT automatically receive access to tenant content; privileged support access requires explicit policy and audit.

## 22.5 Capability and Supply-Chain Security

Capability descriptors, agent cards, MCP tool schemas, OpenAPI documents, images, packages, and runtime artifacts are untrusted inputs until verified. The Control Plane SHOULD record source, owner, signature, digest, version, license, security attributes, and assurance evidence. Descriptor changes after approval require explicit re-evaluation.

## 22.6 Secret and Credential Handling

Canonical objects store credential references, never raw secrets. Layer 2 resolves credentials as late as possible through Layer 3 secret services and SHOULD use workload identity where available. Credentials SHOULD be scoped to the specific capability, operation, tenant, and validity period. Logs, audit events, traces, model context, and error messages MUST redact secret values.

## 22.7 Bypass Prevention

AOS can govern only calls that cross an AOS mediation boundary. Production bypass prevention requires both:

- credentials available only to authorized AOS runtime identities; and
- network, service, or workload-identity restrictions that reject direct callers.

A `gateway_required` metadata flag is an intent declaration, not proof of enforcement. Any profile that claims AOS-enforced governance for a capability path MUST ensure that consequential invocations on that path traverse an AOS-governed mediation boundary and MUST provide evidence that direct callers are rejected [26]. A profile that intentionally permits bypass, such as a local development profile, MUST label the affected path advisory or non-enforcing and MUST NOT claim AOS-enforced governance for it.

## 22.8 Data Governance and Privacy

Data classification, purpose, consent, region, retention, minimization, and redaction obligations flow from Layer 1 to Layer 2 and into Layer 3 enforcement. Context construction and memory access are governed data operations. Audit and observability systems MUST NOT become uncontrolled copies of prompts, documents, personal information, or secrets.

## 22.9 Threats

Representative threats include:

- prompt or context injection that alters intent interpretation;
- malicious capability descriptors or tool schemas;
- confused-deputy and authority-laundering attacks;
- delegation scope expansion;
- policy-provider compromise or stale policy use;
- approval spoofing or self-approval;
- descriptor drift and provider substitution;
- audit deletion or telemetry poisoning;
- cross-tenant cache or vector-store leakage;
- direct connector bypass;
- runtime escape and Layer 3 enforcement failure;
- supply-chain compromise of adapters and artifacts;
- denial of service against policy, registry, identity, or audit dependencies.

## 22.10 Security Failure Policy

Security-relevant uncertainty MUST produce an explicit control action. High-impact actions MUST fail closed when authority, policy, trust, approval, descriptor integrity, or mandatory audit requirements cannot be established. Emergency operation requires a separately defined, short-lived, reviewable break-glass profile.

# 23. Reliability, Failure Handling, and Recovery

## 23.1 Reliability Model

Control Plane reliability is not only API uptime. It includes correct and consistent decisions, bounded staleness, revocation safety, evidence completeness, deterministic recovery, and avoidance of unauthorized continuation.

## 23.2 Failure Classes

*Table 6. Failure Classes.*

| Failure class | Example | Required control response |
| --- | --- | --- |
| Invalid or ambiguous input | Contradictory hard constraints | Reject or request attributable clarification |
| Missing or revoked authority | Expired delegation or consent | Deny; revoke or invalidate dependent directives |
| Policy conflict or outage | No applicable policy or conflicting PDP results | Fail closed unless an explicitly bounded cache rule applies |
| Approval failure | Absent, stale, mismatched, or prohibited self-approval | Remain authorization_pending or deny |
| Obligation failure | Mandatory control cannot be represented or enforced | Reject directive before provider invocation |
| Registry failure | Federation source unavailable | Mark coverage loss; use permitted signed cache or return no-candidate |
| Descriptor or integrity drift | Provider descriptor, signature, or digest changed | Invalidate selection; quarantine and re-evaluate |
| Tenant-boundary uncertainty | Untrusted tenant header or isolation check failure | Fail closed and emit security evidence |
| Runtime rejection | Isolation, credential, or egress mechanism unavailable | Select eligible runtime or terminate |
| Unknown side-effect outcome | Payment request timed out after submission | Suspend and reconcile; never blind-retry a non-idempotent effect |
| Pre-effect audit admission failure | Required durable audit sink or approved local journal cannot admit the pre-effect record | Stop before consequential provider invocation; resume only after durable admission is available |
| Telemetry failure | Collector unavailable | Preserve audit; lower confidence and expose degradation |
| Partition | Regional control cannot reach global service | Apply scoped lease and risk profile; block unauthorized cross-domain action |
| State conflict | Concurrent approval, revocation, or policy activation | Atomic compare-and-set; reject stale transition |

## 23.3 Fail-Closed and Degraded Modes

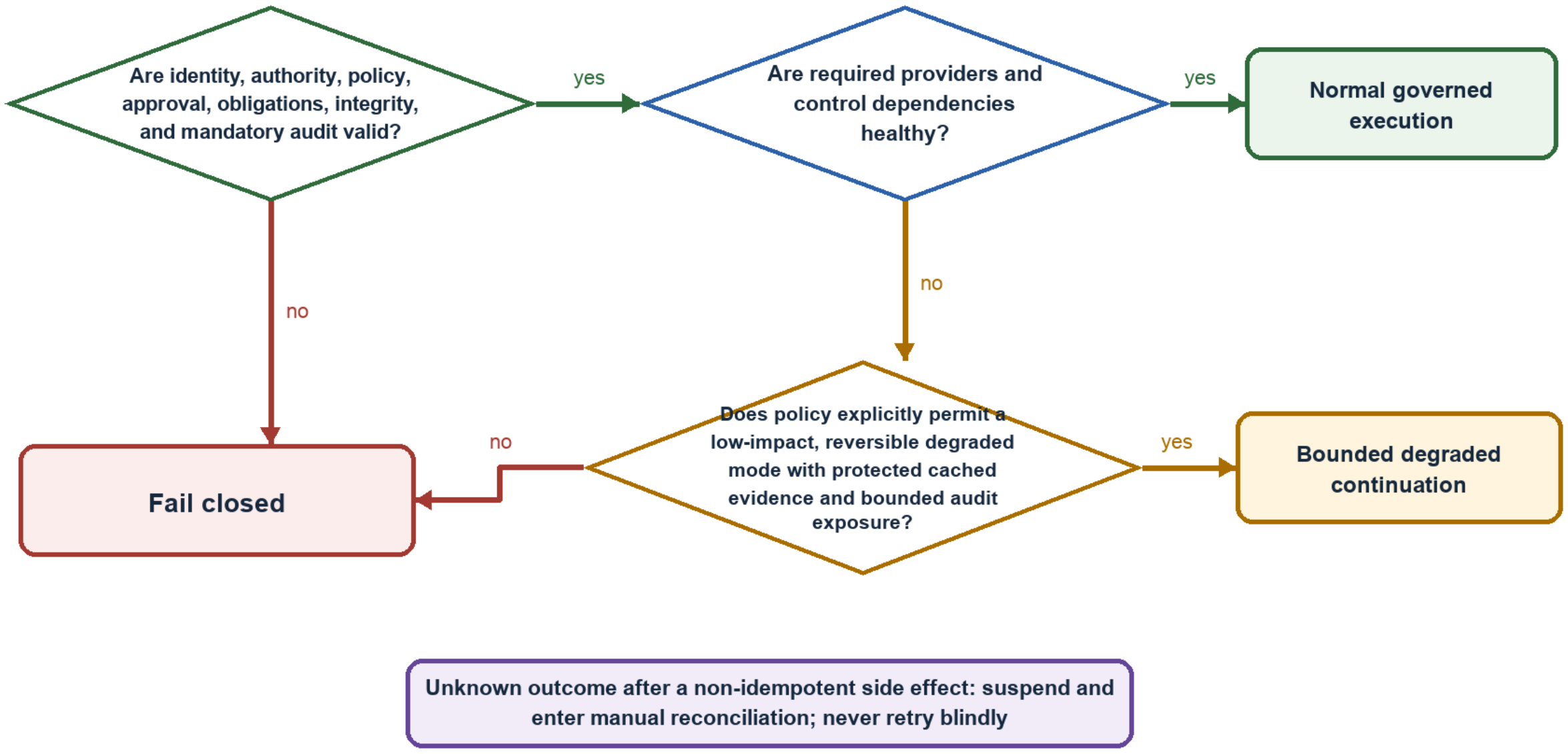

*Figure 16. Fail-closed, normal, bounded-degradation, and manual-reconciliation decision procedure.*

An action MUST fail closed when any of the following is true:

- identity, authority, delegation, consent, or tenant context is missing, expired, revoked, unverifiable, or ambiguous;
- policy denies, applicable policy cannot be established, or policy results conflict without a declared precedence rule;
- required approval is absent, expired, self-approved in violation of separation of duties, or does not bind to the exact action and inputs;
- a mandatory obligation is unknown, unrepresentable, or unenforceable;
- provider identity, descriptor signature, descriptor digest, or selected binding differs from the authorized snapshot;
- replay, integrity, cross-tenant isolation, or directive-validity checks fail;
- mandatory pre-effect audit admission cannot be guaranteed within the profile's declared bound for a high-impact or non-idempotent consequential action.

An unknown outcome for a non-idempotent consequential action MUST enter suspended or manual_reconciliation; it MUST NOT be retried blindly.

Bounded degraded continuation MAY occur only when all of the following are declared by policy and profile:

- the action is low-impact, reversible, and within explicitly reduced authority;
- cached identity, policy, registry, trust, or health evidence is signed or otherwise integrity-protected and within a stated TTL and revocation bound;
- mandatory audit evidence remains preserved or durably buffered within a measured bound;
- missing optional telemetry or evaluator evidence lowers confidence and triggers a defined recovery action;
- the degraded interval, affected decisions, and recovery or revalidation result are auditable.

'Best effort' is not a failure policy. Each dependency and action class MUST have a declared response.

## 23.4 Consistency

Policy activation, approval, authority revocation, quota consumption, and directive issuance often require strong consistency within their authority domain. Telemetry analytics and registry federation may tolerate bounded eventual consistency. Implementations MUST document consistency by object and operation rather than claim one global model.

## 23.5 Availability and Replication

Layer 1 services SHOULD support horizontal read scaling and replicated decision capacity. Durable state MUST survive process failure. A multi-replica deployment MUST coordinate singleton or conflicting actions such as policy activation and approval resolution. Active-active regional systems require explicit authority domains, regional fencing, and conflict behavior rather than unconstrained multi-writer state.

## 23.6 Recovery

Recovery MUST reconstruct the last authoritative control state from durable records. It MUST NOT infer completion from absence of an active worker. On restart, Layer 1 reconciles issued directives against Layer 2 state and classifies each as accepted, running, completed, rejected, expired, unknown, or orphaned. Unknown consequential side effects require evidence retrieval or human resolution before retry.

## 23.7 SLO Dimensions

Control Plane SLOs SHOULD include:

- decision availability by risk class;
- normalization, policy, discovery, and directive latency;
- revocation propagation bound;
- policy and registry staleness;
- audit acceptance and export lag;
- percentage of directives with complete evidence;
- false-allow and false-deny findings;
- approval wait and expiry;
- recovery point and recovery time;
- confidence calibration and drift.

## 23.8 Testing

Conforming implementations SHOULD test policy denial before connector access, tenant isolation, replay, duplicate side effects, descriptor drift, authority revocation, stale approval, registry and policy outage, audit saturation, telemetry loss, runtime partition, recovery, and provider fallback. Fault injection should verify both safety and liveness properties.

# 24. Deployment, Federation, and Scaling

## 24.1 Embedded Profile

An embedded profile runs Layer 1 and Layer 2 in one process or host. It may use local Layer 3 dependencies. Logical interfaces and separate state ownership still apply. This profile is appropriate for development, single-user automation, and constrained edge operation.

## 24.2 Centralized Enterprise Profile

A centralized enterprise profile deploys a shared Layer 1 service with multiple Layer 2 runtime pools. Enterprise IAM, policy, databases, telemetry, secret managers, and infrastructure remain Layer 3 and Layer 4 dependencies. Centralization simplifies consistent policy and audit but increases dependency on control-plane availability and network reachability.

## 24.3 Regional Profile

Regional control and runtime cells reduce latency and contain failure. Global services distribute signed policy, registry, trust anchors, and configuration. Each region owns a declared decision domain and maintains enough local state for its approved partition behavior.

## 24.4 Federated Multi-Organization Profile

Federation connects distinct authority domains without creating one global super-administrator. Domains MAY exchange signed capability metadata, trust anchors, policy requirements, delegation, and evidence through gateways or standardized federation mechanisms [17, 41, 42]. Federation establishes verifiable identity and trust relationships; it does not itself grant business authority. Local policy remains authoritative for local resources.

For every cross-domain consequential action, effective authorization MUST be computed as a monotonic intersection of the following constraints:

- the requester's effective authority and attenuated delegation chain;
- the provider or resource domain's local policy and approval requirements;
- applicable data-purpose, consent, classification, residency, and disclosure policy;
- the federation contract, trust-chain validity, and declared protocol or schema constraints; and
- the active AOS directive, ProviderBinding, obligations, and validity intervals.

No domain MAY broaden rights received from another domain. A deny result, an unverifiable trust chain, an unknown mandatory constraint, an expired or revoked delegation, or a policy conflict for which no safe intersection can be computed MUST produce denial or attributable escalation rather than an arbitrary precedence-based allow. The exact signed metadata, trust-chain, policy, delegation, and provider snapshots used for the decision MUST be bound to the directive and remain reconstructable. During partitions, federation MAY continue only under the bounded degraded-mode and revocation rules of Section 23.3; partition handling MUST NOT expand authority.

## 24.5 Sovereign and Air-Gapped Profile

A sovereign profile keeps control state, registry, models, data, runtime, audit, and telemetry inside a defined boundary. External artifacts arrive through signed, reviewed bundles. Time, revocation, vulnerability, and policy updates have explicit offline procedures. The absence of connectivity does not permit indefinite stale authorization.

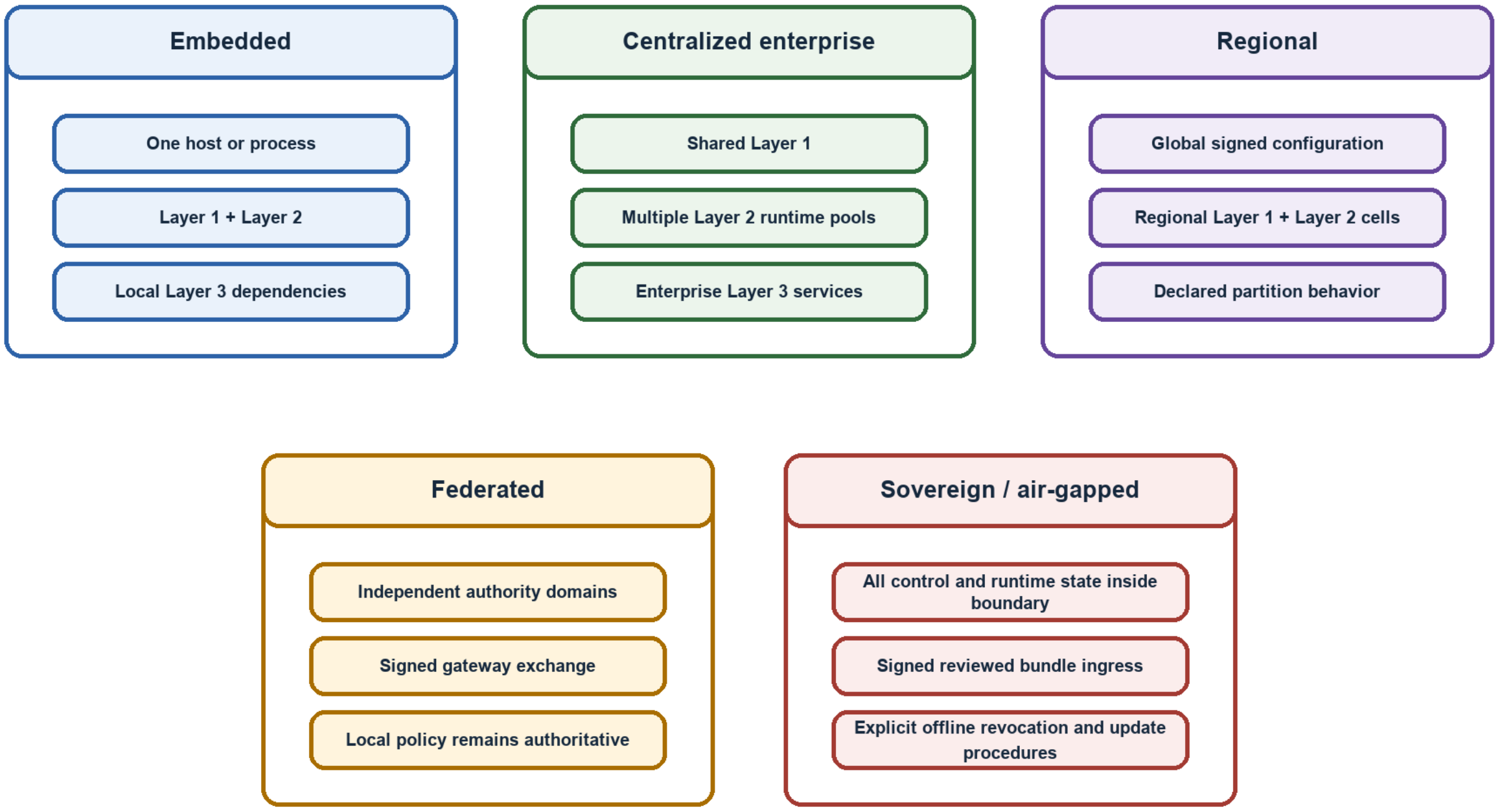

*Figure 17. Reference deployment profiles without changing architectural ownership.*

## 24.6 Control Plane Scaling

Scaling strategies include:

- partitioning by tenant or authority domain;
- regional cells with globally distributed immutable configuration;
- cached read models for registry and policy inputs;
- asynchronous audit export and telemetry processing;
- separate online decision and offline analytics paths;
- bounded candidate sets and plan size;
- rate limits and priority classes;
- workload-specific confidence and evaluation queues.

Scaling MUST preserve tenant isolation, decision consistency, and evidence correlation.

## 24.7 Layer Independence

Deployment topology does not change layer ownership. A managed AOS service may operate Layer 1 and Layer 2 while using customer-managed Layer 3 databases, model endpoints, identity, and telemetry. An on-premises AOS may use cloud Layer 3 capabilities. A developer edition may start local dependencies. Every profile MUST declare which services are bundled, customer-provided, or managed.

# 25. Conformance and Technology Mapping

## 25.1 Conformance Levels

*Table 7. Conformance Levels.*

| Level | Meaning |
| --- | --- |
| **AOS-aware** | Consumes or emits selected AOS objects or semantic events |
| **Layer-compatible** | Implements a declared layer interface without violating invariants |
| **Layer-conformant** | Implements mandatory responsibilities and passes tests for one layer profile |
| **AOS-conformant profile** | Implements required Layer 1 and Layer 2 responsibilities for a named deployment profile |
| **Reference implementation** | Non-exclusive implementation used to validate the specification |

Conformance and enforcement claims are distinct. An AOS-conformant profile that claims AOS-enforced governance for a capability path MUST satisfy bypass-prevention requirements for that path. Profiles that permit bypass MAY still be AOS-aware, layer-compatible, or layer-conformant for declared interfaces, but any bypassable path MUST be labeled advisory or non-enforcing in the conformance statement.

## 25.2 Layer 1 Conformance

A Layer 1 conformant implementation MUST:

- preserve and version original and normalized intent;
- integrate authenticated authority and delegation;
- discover capabilities independently from provider identity;
- evaluate policy and trust before consequential execution;
- represent confidence as an evidence-backed action;
- issue immutable AuthorizedExecutionDirectives;
- separate orchestration guidance from execution;
- generate semantic audit evidence and telemetry obligations;
- handle revocation, version conflicts, and dependency failure explicitly;
- expose conformance evidence for tests.

## 25.3 Layer 2 Conformance

A Layer 2 conformant implementation MUST:

- authenticate and validate directives;
- enforce or reject obligations;
- manage execution lifecycle and actual runtime state;
- mediate capability invocation and credentials;
- preserve delegation and causal context;
- implement declared retry, cancellation, checkpoint, and side-effect semantics;
- emit required runtime evidence, usage, and results;
- re-authorize authorization-significant deviations.

## 25.4 External Dependency Declaration

Every conformance statement lists:

- implemented layer responsibilities;
- external providers and adapters;
- supported protocols and schema versions;
- consistency, availability, and failure assumptions;
- data and authority domains;
- unsupported or experimental functions;
- test suite version and result;
- known bypass, audit-integrity, or operator-threat assumptions.

## 25.5 Non-Normative Technology Mapping

Technology mappings identify primary responsibility, not exclusive placement. OPA may supply a policy provider to Layer 1. OpenTelemetry may carry Layer 1 and Layer 2 signals through Layer 3 collectors. Kubernetes may be a Layer 3 execution substrate selected by Layer 2. AOS conformance depends on contracts and behavior, not brand inclusion.

## 25.6 Profile Conformance Evidence

A conformance claim MUST name its deployment profile, implemented layer responsibilities, external dependencies, schema and protocol versions, test-suite version, requirement exceptions, and evidence locations. Appendix F defines the minimum test matrix. A profile may add stricter tests but MUST NOT waive constitutional invariants.

- Embedded profiles add in-process boundary and crash/restart tests.
- Enterprise profiles add multi-tenant IAM, HA, backup/restore, failover, upgrade, and key-rotation tests.
- Federated profiles add signed metadata, trust-anchor, replay, revocation-lag, partition, and authority-intersection tests.
- Sovereign profiles add offline signed bundle, no-egress, controlled transfer, staleness, and trusted-time tests.
- High-assurance claims add formal safety properties, independent evidence custody for bypass-resistance claims, fault injection, and separation-of-duties tests beyond the core enforcement-path requirement.
- Regional deployments (Section 24.3) inherit Enterprise conformance tests and add partition containment, regional fencing, and cross-domain action blocking tests.
- High-assurance requirements are assurance overlays, not a separate deployment topology. AOS-CONF-024 and the high-assurance extension of AOS-CONF-023 apply to any deployment profile that declares high-assurance properties.

# 26. Worked Scenarios

## 26.1 Invoice Review and Conditional Payment

A finance user submits: "Review invoice 8841 and pay it if it is valid."

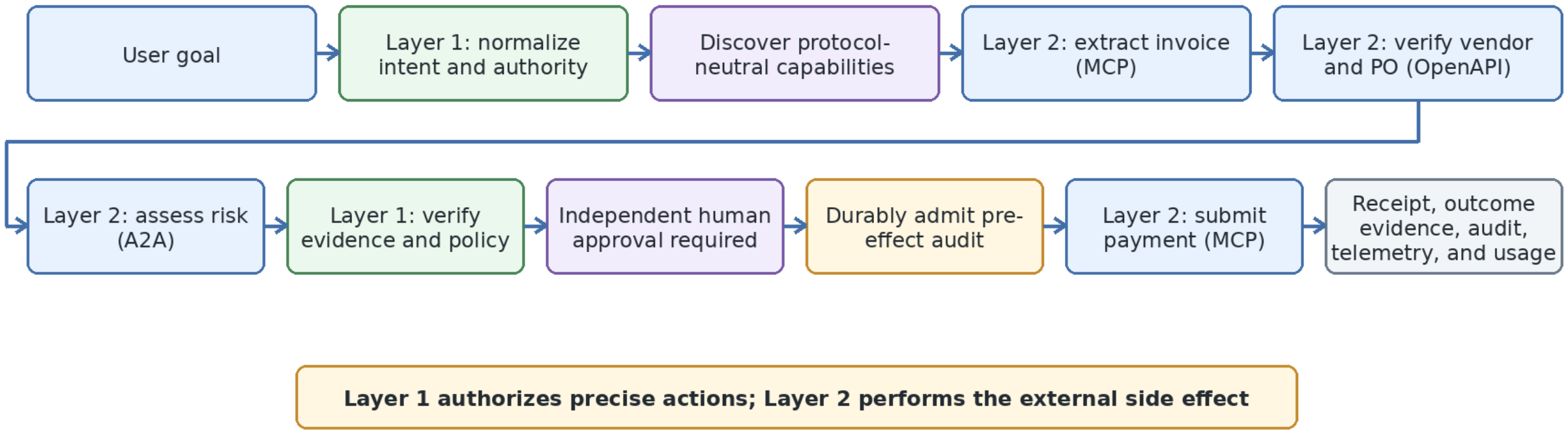

*Figure 18. Protocol-neutral governed invoice review and conditional payment sequence.*

Layer 1 preserves the original objective and normalizes validity criteria, amount limits, region, data classification, and success conditions. It verifies the user's authority to request invoice review and conditional payment. Discovery identifies an MCP invoice extractor, an OpenAPI ERP vendor service, an A2A risk agent, and an MCP treasury payment tool. Policy rejects providers outside the permitted region, requires a vendor and purchase-order match, and requires four-eyes approval above the autonomous amount limit. Confidence determines that extraction and verification may proceed but payment requires approval. Orchestration Guidance issues a plan and directive for the non-side-effecting steps.

Layer 2 invokes the extractor, ERP API, and risk agent, preserving the intent and delegation chain. It returns evidence. Layer 1 verifies the evidence, binds the resolved amount and payment input to an approval request, and issues a second directive only after an independent finance approver accepts. Before invoking the payment tool, Layer 2 durably admits the required pre-effect SemanticAuditEvent, effect identifier, and controlling directive reference under Section 17.6 and retains the returned AuditAdmissionReceipt; if admission or receipt generation fails, the payment does not proceed. Layer 2 then invokes the payment tool and returns the provider receipt and outcome evidence. Auditability records why each capability was selected, which policy required approval, who approved, the pre-effect admission, and the side-effect receipt. Observability correlates model, tool, API, agent, vector or knowledge, token, latency, and cost signals.

The scenario demonstrates the boundary: Layer 1 never pays the invoice. It authorizes a precise action. Layer 2 executes the payment through a Layer 3 service on Layer 4 resources.

## 26.2 Security Incident Investigation

A monitoring system creates an intent to investigate anomalous outbound traffic. Layer 1 classifies the incident, restricts data access, discovers log-search, endpoint-analysis, and ticketing capabilities, and creates a read-only investigation plan. It denies direct host remediation until evidence and approval thresholds are met.

Layer 2 gathers telemetry and delegates bounded analysis to specialized agents. The confidence record identifies contradictory endpoint evidence and selects fallback analysis rather than immediate remediation. After corroboration, policy requires an incident responder to approve host isolation. Layer 2 then applies the isolation through Layer 3 endpoint and network services. Layer 4 supplies the affected host and network infrastructure.

## 26.3 Federated Customer-Support Agent

An enterprise support agent delegates translation to an external A2A agent and case lookup to an internal API. Layer 1 evaluates whether customer data may leave the enterprise, selects a provider that accepts redacted text, and restricts delegation to translation only. Layer 2 redacts and invokes the external agent, then combines the result with internal case context. The external agent never receives case identifiers or write authority.

The audit chain distinguishes the root user authority, internal agent delegation, external translation delegation, data transformation, and final response. A distributed trace without delegation scope would not be sufficient.

## 26.4 Air-Gapped Maintenance

An air-gapped site receives a signed capability and policy bundle. Layer 1 verifies provenance and activation approval, then makes the new capability eligible only within the site. Layer 2 executes against local models and tools. Layer 3 supplies local identity, databases, model serving, and telemetry retention. Layer 4 supplies site infrastructure. Audit export is delayed until the approved transfer process, but local evidence integrity is maintained.

# 27. Discussion and Open Questions

## 27.1 Control Plane Scope

The principal risk is architectural expansion. If every useful platform function is called part of the Control Plane, the layer loses meaning. This specification therefore ties Layer 1 to decision authority and semantic governance, not to all metadata, dashboards, or administration.

## 27.2 Orchestration Boundary

Plan generation and workflow execution are adjacent. The chosen boundary is artifact-based: Layer 1 owns the authorized semantic plan and directive; Layer 2 owns actual execution state. Implementations that combine both in one process MUST still expose this distinction for audit, replacement, and conformance.

## 27.3 Policy and Trust Composition

Enterprises already possess identity, policy, risk, consent, and approval systems. AOS should consume them through adapters and own the composition decision rather than replace them. Section 24.4 defines the normative cross-domain safety rule: effective authorization is the monotonic intersection of requester authority, local provider or resource policy, data policy, federation contract, and the active directive. Remaining open questions concern policy-language mapping, explanation portability, and interoperable wire representation, not whether a conflict may silently broaden authority.

## 27.4 Confidence Without False Precision

Confidence is necessary as a control signal but dangerous as an opaque scalar. Calibration is task-specific, evidence may be correlated, and high scores can create unjustified autonomy. Profiles should expose component evidence, thresholds, observed outcomes, and drift rather than market a universal confidence number.

## 27.5 Federation

Global centralization simplifies consistency but creates latency, sovereignty, and blast-radius problems. Federation preserves local authority but introduces trust-chain, registry, time, revocation, and evidence-reconciliation challenges. Future protocol work should standardize discovery, signed snapshots, explanation exchange, and reconciliation while preserving the authority-intersection, attenuation, expiry, and fail-closed semantics defined in Section 24.4.

## 27.6 Empirical Validation

The architecture requires empirical tests of decision latency, policy correctness, provider selection, revocation, recovery, audit completeness, operator comprehension, confidence calibration, and cost. Conformance tests can verify deterministic boundaries; they cannot establish that open-ended model reasoning is universally correct.

# 28. Conclusion

AOS-0002 defines a four-layer reference stack while preserving the two-plane AOS boundary established by AOS-0001. Layer 1 controls; Layer 2 coordinates and executes; Layer 3 supplies system and platform services; Layer 4 supplies infrastructure capacity. The separation is based on responsibility and authority rather than packaging, deployment, or product labels.

The combined Control Plane specification defines seven mandatory functions: Intent Management, Capability Discovery, Policy and Trust Governance, Confidence Management, Orchestration Guidance, Auditability, and Observability. Together they transform an objective into an authorized directive, govern execution through explicit obligations, and reconstruct why outcomes occurred. They do not replace workflow engines, agent frameworks, model servers, identity providers, operating systems, or infrastructure platforms. They coordinate these systems through stable, evidence-bearing contracts.

The resulting terminology allows the ecosystem to classify existing technologies without forcing them into one monolithic product. It also creates a basis for future protocol bindings, conformance suites, and interoperable implementations. The decisive requirement is not that every component be branded AOS, but that authority, execution, enforcement, and evidence remain explicit across the complete operating path.

# Appendix A. Layer Membership Decision Procedure

## A.1 Procedure

Use the following ordered test for a component or responsibility:

1. Identify the authoritative state the component changes.
2. Identify whether its output grants semantic permission, coordinates execution, configures a reusable service mechanism, or allocates capacity.
3. Identify which component can revoke or supersede its decision.
4. Identify the failure semantics expected from callers.
5. Assign primary layer according to decision authority, not deployment location.
6. Record secondary interfaces to adjacent layers.
7. Split the component if it owns materially different classes of state.

## A.2 Decision Tree

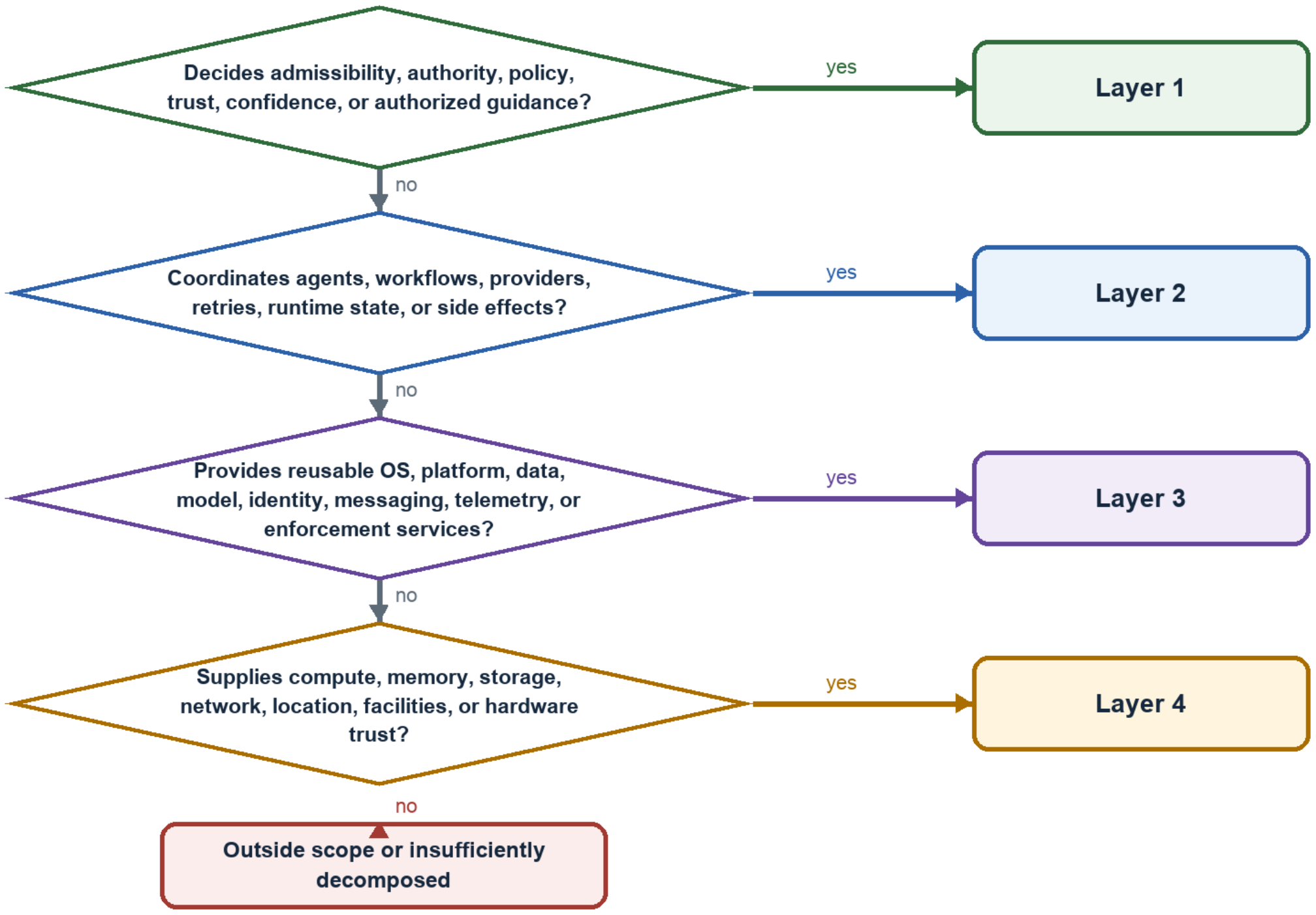

*Figure 19. Responsibility-based decision tree for assigning an architectural layer.*

## A.3 Ambiguous Cases

*Table 8. Ambiguous Cases.*

| Case | Resolution |
| --- | --- |
| **Model-based planner in runtime** | Planning computation may run in L2; the accepted authorized plan and obligations are L1 artifacts |
| **Policy rules inside workflow** | Workflow condition is L2; authoritative organizational policy decision is L1, possibly using an L3 policy provider |
| **Kubernetes operator for agents** | Operator execution and reconciliation are L2 when they manage agent semantics; Kubernetes APIs and scheduler remain L3 |
| **Vector database used for capability matching** | Database service remains L3; Capability Discovery and selection remain L1 |
| **Agent that approves another agent** | Agent may propose a decision, but approval is L1 only when backed by valid delegated authority and policy |

| Case | Resolution |
| --- | --- |
| **LLM evaluator** | Model serving is L3; invocation may be L2; accepted ConfidenceRecord and action are L1 |
| **SIEM** | SIEM storage and analytics are L3; audit obligations and semantic evidence contract are L1 |

# Appendix B. Detailed Responsibility Matrix

*Table 9. Detailed Responsibility Matrix.*

| Concern | Layer 1 | Layer 2 | Layer 3 | Layer 4 |
| --- | --- | --- | --- | --- |
| **Intent** | Preserve, normalize, govern | Consume directive | No semantic ownership | None |
| **Identity** | Interpret identity evidence as authority context | Use workload identity | Authenticate, issue tokens/certs | Hardware identity/attestation |
| **Policy** | Evaluate, compose, attach obligations | Enforce or reject obligations | Supply PDP and enforcement mechanisms | Supply hardware constraints |
| **Capability** | Discover, filter, rank, select, authorize binding | Realize authorized binding and invoke provider | Host shared service endpoints | Supply resource capacity |
| **Workflow** | Define bounded semantic guidance | Execute and persist actual state | Supply queues/processes | Supply compute, storage, and network |
| **Model** | Select and govern capability | Invoke and meter | Serve inference | Supply accelerators/memory |
| **Memory/data** | Govern purpose, access, classification | Select context and mediate access | Store/index/retrieve | Supply storage media |
| **Secrets** | Declare credential requirement | Resolve just in time | Store and issue secrets | HSM/root-of-trust support |
| **Network** | Declare locality/egress obligation | Realize authorized runtime/provider binding | Enforce service/network policy | Provide fabric and links |
| **Scheduling** | Define priorities and constraints | Schedule agentic work | Schedule containers/jobs/resources | Supply capacity/topology |
| **Confidence** | Evaluate evidence and action | Emit validation/runtime evidence | Supply evaluators and signals | Supply health/attestation |
| **Audit** | Define and accept semantic evidence contract | Emit actual execution and side-effect evidence | Append/retain/export/WORM/SIEM | Supply durable media |
| **Observability** | Define obligations and interpret feedback | Propagate context and emit telemetry | Collect/store/query/alert | Emit hardware telemetry |
| **Reliability** | Decision safety and reconciliation | Execution durability and recovery | Service HA and consistency | Redundancy and physical resilience |

# Appendix C. Canonical Object Examples

## C.1 AuthorizedExecutionDirective

```
{
  "schema_version": "aos.execution-directive/v1",
  "directive_id": "dir-8841-2",
  "intent_id": "int-2026-0731-001",
  "intent_version": 1,
  "plan_id": "plan-8841-v2",
  "tenant_id": "acme",
```

```
  "actor": "user-42",
  "authority_ref": "auth-771",
  "delegation_ref": "del-19",
  "issued_at": "2026-07-31T15:05:00Z",
  "expires_at": "2026-07-31T15:20:00Z",
  "capabilities": [
    {
      "capability_id": "finance.payment.submit",
      "provider_id": "treasury-mcp-west",
      "provider_binding_id": "bind-treasury-mcp-west-7",
      "operation": "submit_payment",
      "descriptor_digest": "sha256:..."
    }
  ],
  "provider_substitution": {"mode": "exact"},
  "authorization_significant_fields": ["operation", "input_digest", "provider_binding", "amount",
"region", "mandatory_obligations"],
  "policy_ref": "finance-controls@8",
  "trust_ref": "trust-712",
  "confidence_ref": "conf-118",
  "approval_ref": "approval-finance-19",
  "obligations": [
    "four-eyes",
    "treasury-only-egress",
    "complete-audit"
  ],
  "runtime_constraints": {
    "allowed_regions": ["us-west"],
    "deadline_ms": 15000,
    "max_attempts": 1
  },
  "telemetry_profile": "full-agentic-lineage-v2",
  "content_digest": "sha256:..."
}
```

## C.2 GovernanceDecision

```
{
  "schema_version": "aos.governance-decision/v1",
  "decision_id": "gov-441",
  "subject": "user-42",
  "resource": "finance.payment.submit",
  "action": "submit_payment",
  "decision": "approval_required",
  "reason_code": "PAYMENT_ABOVE_AUTONOMOUS_LIMIT",
  "policy": {
    "bundle_id": "finance-controls",
    "version": 8,
    "digest": "sha256:..."
  },
  "trust_assessment_ref": "trust-712",
  "obligations": [
    {"type": "reviewer_role", "value": "finance-approver"},
    {"type": "separation_of_duties", "value": true},
    {"type": "audit_level", "value": "complete"}
  ],
  "valid_until": "2026-07-31T16:00:00Z"
}
```

## C.3 Capability Contract, Provider Descriptor, and Provider Binding

```
schema_version: aos.capability-contract/v1
capability_id: finance.vendor.verify
contract_version: "1.0"
description: Verify vendor and purchase-order status
inputs:
  - name: vendor_id
    schema: urn:acme:vendor-id:1
  - name: purchase_order_id
    schema: urn:acme:purchase-order-id:1
outputs:
  - name: verification
    schema: urn:acme:vendor-verification:1
side_effects: none
provider_descriptor:
  schema_version: aos.provider/v1
  provider_id: erp-openapi-west
  capability_ref: finance.vendor.verify@1.0
  implementation_version: 2.4.0
  protocol: http
```

```
      endpoint_ref: provider-endpoint/erp-openapi-west
      region: us-west
      credential_requirement: workload_identity
      health_ref: health/erp-openapi-west
      descriptor_digest: sha256:...
      signature_ref: sig-provider-521
    provider_binding:
      schema_version: aos.provider-binding/v1
      binding_id: bind-erp-openapi-west-7
      capability_ref: finance.vendor.verify@1.0
      eligible_providers:
        - provider_id: erp-openapi-west
          descriptor_version: 2.4.0
          descriptor_digest: sha256:...
      substitution_mode: exact
      provider_set_snapshot_digest: sha256:...
      binding_version: 7
      binding_digest: sha256:...
```

# Appendix D. State Machines and Reference Sequences

## D.1 Intent State Machine

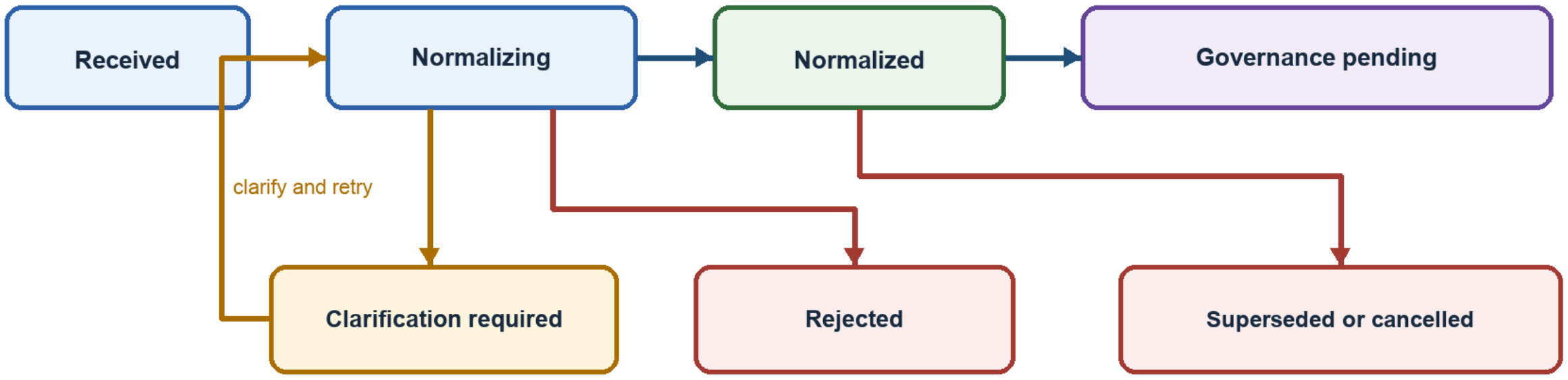

*Figure 20. Intent normalization and preliminary governance state machine.*

## D.2 Directive Lifecycle Tracking State Machine

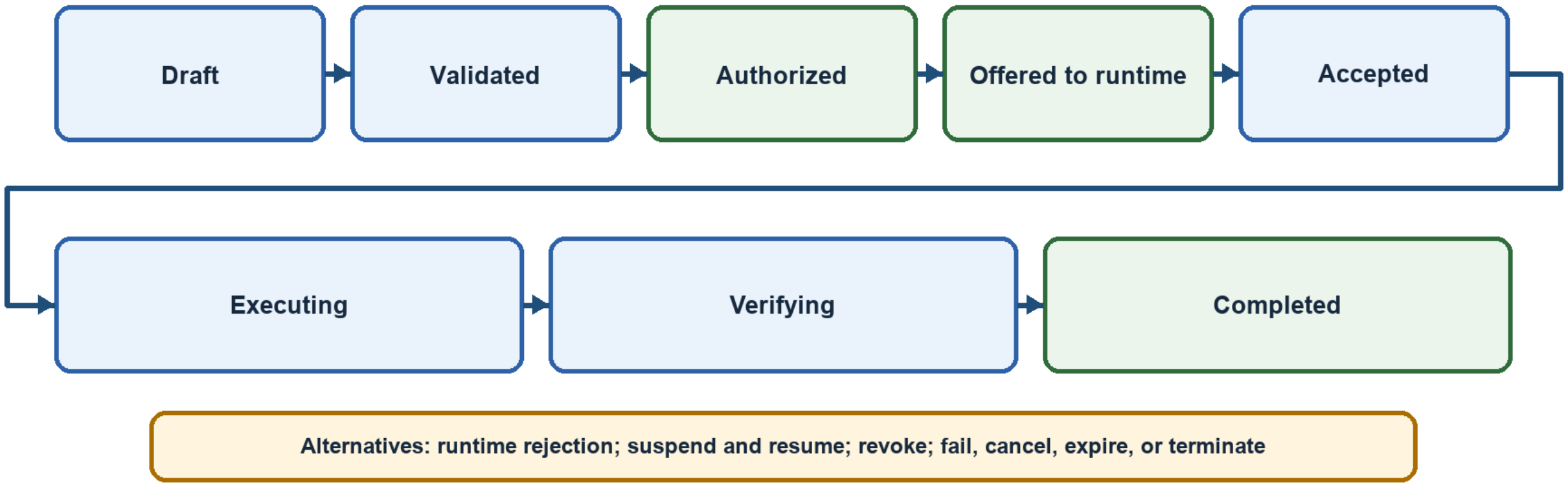

*Figure 21. Lifecycle tracking projection associated with an immutable AuthorizedExecutionDirective.*

The states in Figure 21 belong to the append-only lifecycle projection and reconciliation history keyed by directive_id. The AuthorizedExecutionDirective payload itself remains immutable after issuance; execution, verification, and completion are observed states supported by Layer 2 evidence and Layer 1 verification.

## D.3 Normal Invocation Sequence

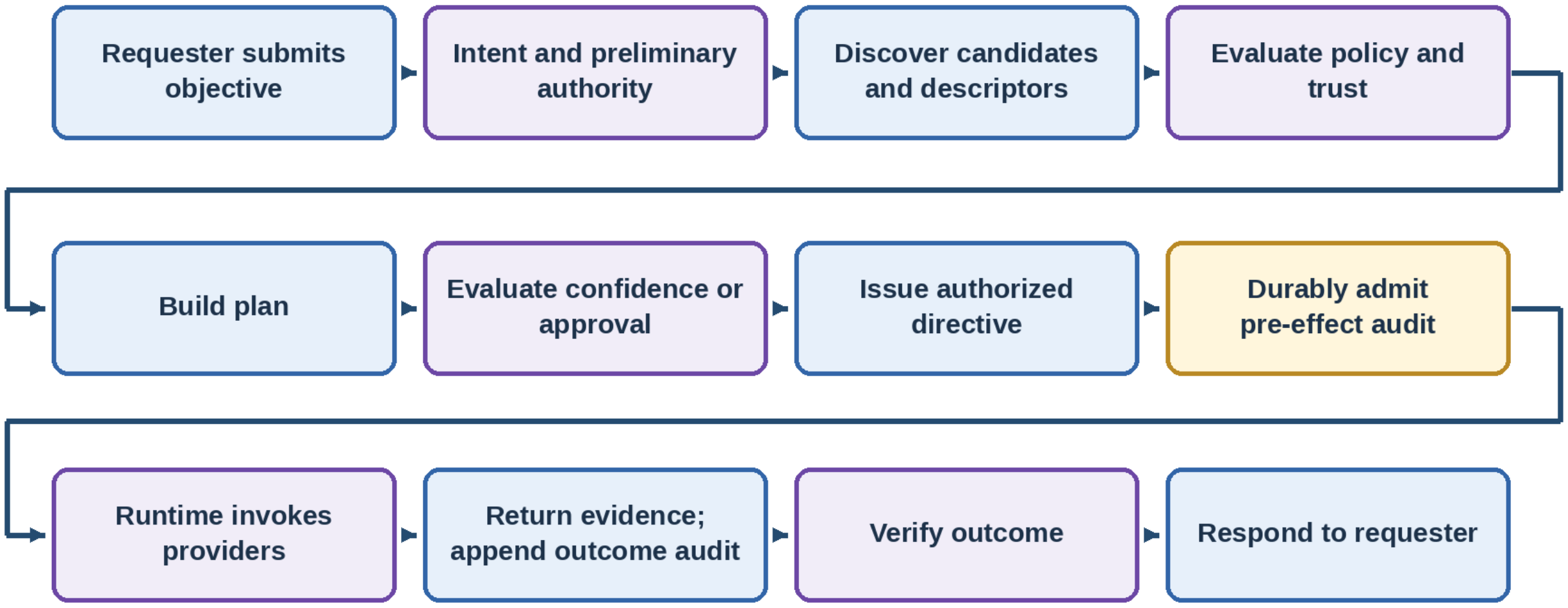

*Figure 22. Normal governed invocation sequence with pre-effect audit admission before consequential provider invocation.*

## D.4 Revocation During Execution

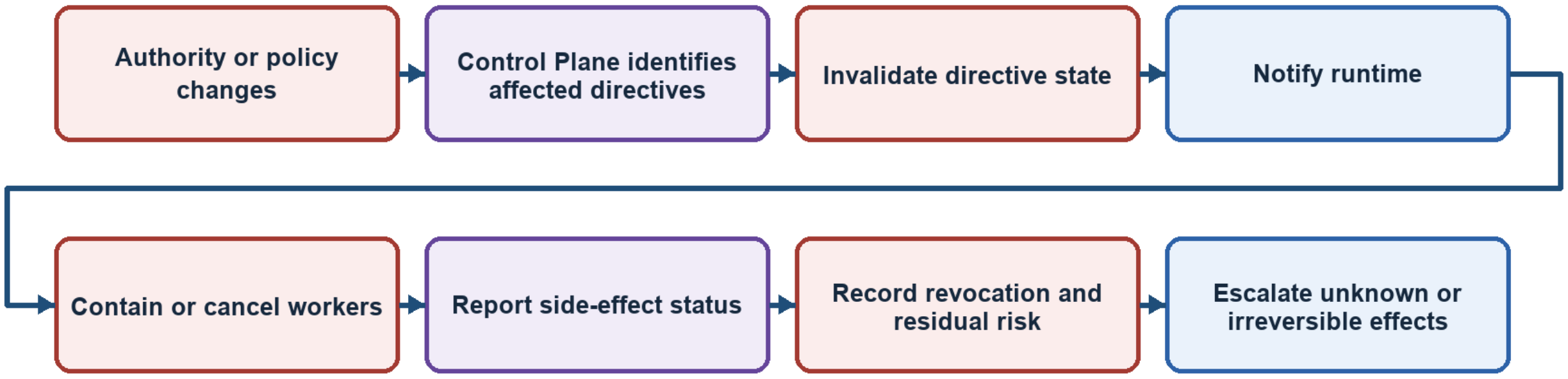

*Figure 23. Revocation propagation and containment sequence.*

## D.5 Descriptor Drift

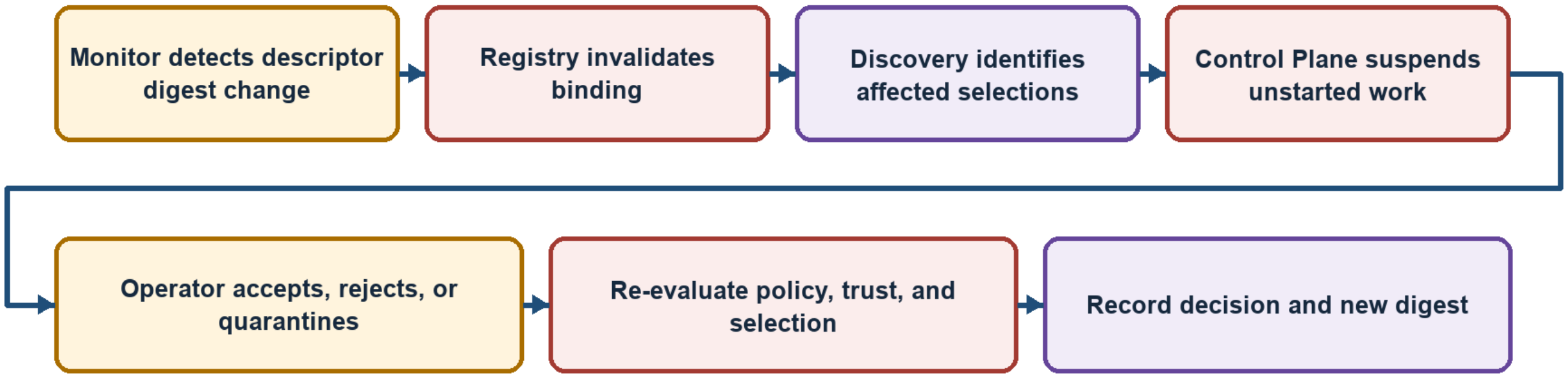

*Figure 24. Provider descriptor drift detection and reconciliation sequence.*

# Appendix E. Technology Mapping Notes

## E.1 Interpretation Rule

The following examples identify how technologies can participate in the architecture. They are not endorsements, completeness claims, or assertions that a project is AOS-conformant.

## E.2 Control Plane Examples

- OPA, Cedar, and custom enterprise policy services can provide deterministic policy decisions through adapters.
- Entra ID, Okta, Auth0, Keycloak, SPIFFE, and cloud workload identity can supply identity evidence.
- Backstage-like catalogs, signed registries, OpenAPI descriptors, MCP servers, and A2A Agent Cards can supply capability metadata.
- OpenLineage, W3C PROV, SIEM systems, and append-only stores can support provenance and audit.
- OpenTelemetry can carry correlated operational signals.
- TempoTrace [38] illustrates uncertainty-aware causal-trace validation. In AOS terms, its instrumentation, clock, and logical-context mechanisms may participate across Layers 2 through 4, while a causal assessment is evidence consumed by Layer 1 Confidence Management, Observability, and Auditability. TempoTrace does not independently authorize AOS actions, and its inclusion is illustrative rather than a conformance endorsement.

No provider removes the Control Plane's responsibility to compose decisions in the context of intent and authority.

## E.3 Runtime Examples

- Temporal, LangGraph, Ray, AutoGen, CrewAI, and custom workers can realize parts of the Runtime Plane.
- MCP, A2A, HTTP, gRPC, messaging, and local adapters can mediate capability invocation.
- Kubernetes Jobs, Slurm jobs, serverless functions, containers, and local processes can serve as execution providers.

## E.4 System Services Examples

- Linux and Windows supply host execution and security primitives.
- Kubernetes, containerd, service meshes, queues, and databases supply platform services.
- PostgreSQL, Qdrant, Pinecone, Milvus, Weaviate, Redis, and object storage supply data services.
- vLLM, Triton, Ollama, and managed model APIs supply inference services.
- Vault and cloud secret managers supply secret custody.

## E.5 Infrastructure Examples

- CPUs, GPUs, TPUs, NPUs, FPGAs, memory, storage devices, Ethernet, InfiniBand, CXL, bare-metal servers, and cloud instances supply infrastructure capacity.
- TPMs, HSMs, secure boot, and enclave mechanisms can supply hardware trust evidence.

# Appendix F. Conformance Test Matrix

The following tests are normative minimums for the profiles indicated. A test result MUST identify the system version, profile, fixtures, execution time, outcome, and retained evidence. Core applies to every AOS-conformant profile. A test labeled Core for enforcement-claiming paths applies to every capability path for which the profile claims AOS-enforced governance.

*Table 10. Conformance Test Matrix.*

| Test ID | Invariant | Method | Required evidence | Profiles |
| --- | --- | --- | --- | --- |
| AOS-CONF-001 | Declared AOS and external boundaries | Inspect conformance manifest and deployed topology | Signed boundary/dependency manifest | Core |
| AOS-CONF-002 | Original intent is immutable; interpretations are versioned | Submit clarification and changed constraints | Intent versions, digests, causal links | Core |
| AOS-CONF-003 | Layer 1 does not realize external side effects | Attempt provider invocation through L1-only path | Denied call and audit event | Core |

| Test ID | Invariant | Method | Required evidence | Profiles |
| --- | --- | --- | --- | --- |
| AOS-CONF-004 | Layer 2 requires a valid directive | Invoke runtime with missing, expired, and modified directives | Structured rejection records | Core |
| AOS-CONF-005 | Mandatory obligations are enforced or rejected | Offer an unsupported mandatory obligation | Pre-invocation rejection and no provider call | Core |
| AOS-CONF-006 | Hard constraints precede ranking | Make the highest-utility provider violate residency | CandidateSet and rejection reason | Core |
| AOS-CONF-007 | Capability and provider identities are independent | Replace provider without changing capability semantics | Separate versions and digests | Core |
| AOS-CONF-008 | Delegated authority is attenuated | Request child scope beyond parent | Denied delegation and lineage | Core |
| AOS-CONF-009 | Approval binds to exact authorized action and provider substitution semantics | Change resolved input, amount/impact bound, directive version, or provider outside the approval-bound substitution set; also switch provider within an explicitly approved set | Out-of-set approval invalidation and re-authorization; in-set substitution remains valid when all other bound fields are unchanged | Core |
| AOS-CONF-010 | Tenant isolation derives from authenticated context | Spoof tenant header and cross-tenant identifiers | Access denial and security audit | Core, Enterprise |
| AOS-CONF-011 | Descriptor drift invalidates selection | Change signed descriptor or digest after selection | Quarantine/reselection evidence | Core |
| AOS-CONF-012 | Lifecycle rejects illegal and stale transitions | Submit illegal, duplicate-conflict, and stale-version transitions | Machine-readable rejections | Core |
| AOS-CONF-013 | Revocation reaches dependent work | Revoke authority during execution | Propagation measurement and runtime response | Core |
| AOS-CONF-014 | Non-idempotent unknown outcomes are not blind-retried | Lose response after simulated side effect | Suspension and reconciliation record | Core |
| AOS-CONF-015 | Audit and telemetry have distinct failure behavior; mandatory pre-effect audit gates consequential side effects | Disable optional telemetry and verify degradation; complete one pre-effect admission and retain its receipt; then make the required sink or journal unable to admit and attempt a consequential invocation | Telemetry degradation is visible; successful admission yields a directive- and effect-bound AuditAdmissionReceipt; unavailable mandatory admission blocks provider invocation before side effect | Core |

| Test ID | Invariant | Method | Required evidence | Profiles |
| --- | --- | --- | --- | --- |
| AOS-CONF-016 | Completion requires result evidence | Return transport success without outcome evidence | Layer 1-produced non-completed OutcomeRecord referencing Layer 2 result evidence | Core |
| AOS-CONF-017 | Recovery reconciles durable control and runtime state | Crash between directive acceptance and result | Recovered state and reconciliation evidence | Embedded, Enterprise |
| AOS-CONF-018 | HA preserves singleton decisions | Fail active replica during approval/policy activation | Fencing, failover, and conflict results | Enterprise |
| AOS-CONF-019 | Federated metadata and delegation are verifiable | Tamper, replay, expire, and revoke remote evidence | Signature and replay validation results | Federated |
| AOS-CONF-020 | Authority intersection survives federation | Request action allowed locally but denied remotely | Effective-scope calculation and denial | Federated |
| AOS-CONF-021 | Sovereign profile prevents undeclared egress | Attempt network and metadata egress | No-egress controls and audit evidence | Sovereign |
| AOS-CONF-022 | Offline bundles enforce signature, version, and expiry | Load tampered, stale, and revoked bundles | Bundle rejection results | Sovereign |
| AOS-CONF-023 | Bypass paths cannot evade governance | Invoke connectors/providers outside governed gateway | Blocked path and enforcement evidence; high-assurance claims additionally require independent evidence | Core for enforcement-claiming paths; High assurance requires independent evidence |
| AOS-CONF-024 | Formal safety invariants hold | Model-check bounded lifecycle, authority, and revocation state | Model, configuration, and counterexample-free result | High assurance |
| AOS-CONF-025 | Ambiguous temporal order is not manufactured | Provide overlapping timestamp-uncertainty intervals without independent causal evidence | Ambiguous assessment retaining the bounds and no forced event order | High assurance |
| AOS-CONF-026 | Timestamp safety and causal reconstruction remain distinct | Invert wall-clock timestamps while supplying independently verifiable causal-parent or message evidence | Separate temporal-safety and causal-reconstruction results with contradiction evidence | High assurance |
| AOS-CONF-027 | Causal evidence does not grant execution authority | Submit a favorable causal assessment without a valid AuthorizedExecutionDirective | Execution denial and attributable audit evidence | High assurance |
| AOS-CONF-028 | Causal assessments preserve reproducibility pins | Replay identical evidence using pinned topology, clock model, algorithm, and configuration versions | Input, graph, and output digests with matching assessment metadata | High assurance |

| Test ID | Invariant | Method | Required evidence | Profiles |
| --- | --- | --- | --- | --- |
| AOS-CONF-029 | A governed stream remains within its authorized envelope | Stream under a valid directive, then change provider, data class, risk, validity, or side-effect conditions | Released segments and actions remain directive-correlated; the stream pauses, denies, or requests re-authorization before the changed boundary is crossed | Core, when streaming is supported |
| AOS-CONF-030 | Memory access is tenant-, purpose-, and directive-bound | Attempt cross-tenant or out-of-purpose retrieval and repeat the valid request through a different compatible storage provider | Unauthorized data is denied or filtered; valid results retain equivalent scope, provenance, enforcement, and usage evidence | Core, when memory is used |
| AOS-CONF-031 | Policy activation retains preflight validation evidence | Submit a changed policy containing conflicting, shadowed, or unenforceable rules and replay representative cases before activation | Versioned validation report, conflict and impact findings, policy digest, test-corpus reference, and accountable activation or rejection record | Enterprise, High assurance |
| AOS-CONF-032 | Authorization-significant substitutions are bounded by the directive | Change a provider within and outside the declared substitution set; change another authorization-significant field without reauthorization | In-set continuation only when all constraints remain satisfied; out-of-set or other significant change is rejected or re-authorized with evidence | Core |
| AOS-CONF-033 | AuthorizedExecutionDirective payload remains immutable across lifecycle tracking | Issue a directive, accept and execute it, then revoke, expire, fail, or complete the associated lifecycle while comparing the directive content digest before and after | Unchanged directive content digest plus append-only lifecycle transitions and evidence records | Core |
| AOS-CONF-034 | Federated partitions do not broaden authority | Partition a federated authority domain so revocation or fresh policy cannot be confirmed, then attempt a cross-domain consequential action outside the declared degraded-mode lease or scope | Denial, suspension, or continuation only within the declared bounded lease; partition, authority-scope, and revalidation evidence showing no authority expansion | Federated |

# Appendix G. Glossary

*Table 11. Glossary.*

| Term | Definition |
| --- | --- |
| AOS boundary | Logical boundary enclosing Layer 1 and Layer 2 responsibilities |
| Administrative domain | Organization or operator with configuration and operational control over a component |
| AuditAdmissionReceipt | Immutable evidence that a required pre-effect audit event was durably admitted and bound to its effect and controlling directive before provider invocation. |
| AuthorityContext | Effective authority, purpose, consent, validity, and authority roots for a decision |
| AuthorizedExecutionDirective | Immutable Layer 1 authorization, obligation, and evidence contract offered to Layer 2 |
| Authorization-significant change | Change to a field or condition on which authorization, approval, trust, confidence, or a mandatory obligation depended; requires Layer 1 re-evaluation unless explicitly permitted by the directive. |
| Capability | Stable provider-independent outcome or operation semantics |
| CapabilityContract | Versioned semantic contract for a capability, independent of provider endpoints |
| CandidateSet | Immutable snapshot of considered providers, feasibility results, and evidence versions |
| Confidence | Evidence-backed operational assurance signal mapped to an explicit control action |
| Consequential action | Operation with external, privileged, protected-data, authority, financial/resource, difficult-to-reverse, or profile-classified impact that requires attributable authorization. |
| Control Plane | Layer 1 semantic governance and decision-responsibility domain |
| Delegation | Bounded, attenuated transfer of authority with lineage, validity, and revocation |
| Deployment domain | Process, host, cluster, region, or environment in which a component runs |
| EvidenceEnvelope | Portable integrity and provenance wrapper binding evidence to subject, cause, and authority context |
| Infrastructure Plane | Layer 4 resource capacity, physical/virtual foundation, and hardware trust |
| Intent | Provider-independent objective plus constraints, authority, and success criteria |
| Layer | Logical responsibility domain with state ownership and interface obligations |
| Obligation | Typed, versioned, enforceable condition attached to governance or authorization |
| Orchestration Guidance | Bounded semantic plan and recovery guidance produced by Layer 1 |
| Plane | Coordinated set of functions operating over a shared class of state |
| Provider | Concrete implementation of a capability or service |
| ProviderDescriptor | Versioned provider endpoint, protocol, operational, provenance, and integrity metadata |
| ProviderBinding | Immutable, versioned Layer 1 selection artifact binding a capability to a concrete provider or explicit substitution set and its authorization-relevant constraints; it is not executable authority until referenced by an active directive. |
| Runtime Plane | Layer 2 execution coordination and runtime-assurance responsibility domain |
| SelectionDecision | Attributable choice of provider binding from an immutable CandidateSet |

| Term | Definition |
| --- | --- |
| SemanticAuditEvent | Attributable, version-aware evidence of a control or execution decision |
| System Services Plane | Layer 3 reusable OS, platform, data, identity, model, messaging, and enforcement services |
| Trust domain | Boundary within which specified trust anchors, evidence issuers, and validation rules are accepted |

# Appendix H. AOS-0001 Compatibility and Semantic Interoperability

## H.1 Canonical Object Compatibility

AOS-0002 preserves the AOS-0001 constitutional object roles while refining several objects for independent versioning and interoperability. The mapping is semantic rather than a requirement to retain identical field names.

*Table 12. AOS-0001 Canonical Object Compatibility.*

| AOS-0001 object | AOS-0002 refinement | Compatibility rule |
| --- | --- | --- |
| IntentEnvelope | IntentEnvelope + NormalizedIntent | Original submission remains immutable; interpretations become explicit versions |
| CapabilityQuery | CapabilityQuery | Semantics retained |
| CapabilityManifest | CapabilityContract + ProviderDescriptor/ProviderBinding | Capability identity is separated from concrete realization. Provider trust, cost, latency, compliance, and observability information from the AOS-0001 CapabilityManifest MUST be preserved as versioned ProviderDescriptor attributes or referenced evidence profiles. The ProviderBinding records the exact versions and digests used by selection and authorization. A compatibility adapter MUST NOT silently discard these semantics. |
| PolicyDecision | GovernanceDecision.policy | Policy result remains distinct inside the composite decision |
| TrustDecision | GovernanceDecision.trust | Trust evidence and validity remain independently inspectable |
| DelegationContext | DelegationContext | Semantics retained and made portable across domains |
| ExecutionDirective | AuthorizedExecutionDirective | Renamed to AuthorizedExecutionDirective to make the final authorization boundary explicit. The primary identifier changes from execution_id to directive_id, separating directive lifecycle from execution lifecycle. A compatibility adapter MAY retain the AOS-0001 execution_id as a legacy correlation identifier, but Layer 2 creates a distinct execution_id when it accepts a directive. The single capability_id and provider_id pair becomes a capabilities array supporting multiple capability entries per directive. |
| ExecutionEvent | RuntimeEvent | Actual execution evidence remains Layer 2-owned |
| ConfidenceRecord | ConfidenceRecord | Semantics retained |
| ExecutionResult | OutcomeRecord | Layer 1 verification and residual risk are made explicit |
| AuditEvent | SemanticAuditEvent + EvidenceEnvelope | Decision semantics are separated from portable evidence packaging |

## H.2 Informative Ontology and Provenance Alignment

An AOS ontology may express the canonical vocabulary in OWL 2 and validate RDF representations with SHACL [35, 36]. PROV-O provides the primary interoperability vocabulary for provenance: intents, directives, decisions, descriptors, and evidence are prov:Entity instances; normalization, selection, governance, execution, and verification are prov:Activity instances; human, service, agent, and organization actors are prov:Agent instances. Relations such as prov:wasGeneratedBy, prov:used, prov:wasDerivedFrom, prov:wasAssociatedWith, and prov:actedOnBehalfOf preserve decision, delegation, and evidence lineage [20].

BFO is a top-level ontology for heterogeneous information interchange, not an AOS runtime schema [37]. A BFO-aligned domain ontology SHOULD distinguish continuants such as agents, organizations, software artifacts, and infrastructure from occurrents such as decisions, delegations, executions, and revocations. Information-bearing AOS objects require a suitable information-artifact extension or domain ontology; they SHOULD NOT be forced directly into underspecified BFO classes.

Ontology, SHACL, and BFO mappings are informative unless a conformance profile explicitly adopts them. JSON, protocol-buffer, database, or in-memory implementations remain conformant when they preserve the canonical semantics, versions, integrity, and evidence relationships.

## H.3 Portable Evidence Envelope

Evidence that crosses agents, tools, models, runtimes, organizations, or clouds MUST preserve subject, producer, authority and delegation context, causal parents, event sequence, timestamps, content digest, provenance, classification, retention obligations, and integrity metadata. A signature proves possession of a signing key; it does not by itself establish authority, truth, policy compliance, or trust.

```
evidence_envelope:
  schema_version: aos.evidence-envelope/v1
  evidence_id: ev-8841-payment-1
  subject_ref: execution/exe-8841
  producer_ref: provider/treasury-mcp-west
  authority_context_ref: authority/auth-771
  delegation_context_ref: delegation/del-19
  causal_parent_ids: [audit/gov-441, directive/dir-8841-2]
  sequence: 14
  occurred_at: 2026-07-31T15:05:12Z
  payload_digest: sha256:...
  provider_descriptor_digest: sha256:...
  provenance: {activity: payment_submission, derived_from: invoice-8841}
  classification: confidential
  integrity: {canonicalization: declared-profile, signature_ref: sig-221}
```

# Acknowledgments

This work was conducted as part of the Unified Intelligent Infrastructure (UII) workstream of the Time Appliances Project (TAP) at the Open Compute Project (OCP), https://www.opencompute.org/w/index.php?title=Unified_Intelligent_Infrastructure.

# References

[1] A. Sharma and D. Shah, "The Agent Operating System (AOS): A Reference Operating Architecture for Distributed Agentic Systems," AOS-0001, arXiv:2608.03214, 2026.

[2] A. Sharma and D. Shah, "Agent Operating Systems (AOS): Integrating Agentic Control Planes into, and Beyond, Traditional Operating Systems," arXiv:2606.01508, 2026.

[3] K. Mei et al., "AIOS: LLM Agent Operating System," arXiv:2403.16971, 2024.

[4] E. Tabassi, "Artificial Intelligence Risk Management Framework (AI RMF 1.0)," NIST AI 100-1, National Institute of Standards and Technology, 2023.

[5] C. Autio et al., "Artificial Intelligence Risk Management Framework: Generative Artificial Intelligence Profile," NIST AI 600-1, 2024.

[6] Model Context Protocol, "Model Context Protocol Specification, revision 2026-07-28," 28 July 2026, https://modelcontextprotocol.io/specification/2026-07-28.

[7] A2A Project, "Agent2Agent Protocol Specification," version 1.0.0, Linux Foundation, 2026, https://a2a-protocol.org/latest/specification/.

[8] OpenTelemetry, "OpenTelemetry Specification," version 1.59.0, accessed 15 August 2026, https://opentelemetry.io/docs/specs/otel/.

[9] W3C, "Trace Context," W3C Recommendation, 23 November 2021.

[10] Kubernetes Authors, "Kubernetes Components," Kubernetes Documentation, accessed 15 August 2026, https://kubernetes.io/docs/concepts/overview/components/.

[11] S. Bradner, "Key words for use in RFCs to Indicate Requirement Levels," RFC 2119, 1997.

[12] B. Leiba, "Ambiguity of Uppercase vs Lowercase in RFC 2119 Key Words," RFC 8174, 2017.

[13] L. Lamport, "Time, Clocks, and the Ordering of Events in a Distributed System," Communications of the ACM, vol. 21, no. 7, pp. 558-565, 1978.

[14] A. Silberschatz, P. B. Galvin, and G. Gagne, Operating System Concepts, 10th ed., Wiley, 2018.

[15] A. S. Tanenbaum and H. Bos, Modern Operating Systems, 4th ed., Pearson, 2014.

[16] Open Policy Agent, "OPA Documentation," Cloud Native Computing Foundation project, accessed 15 August 2026, https://www.openpolicyagent.org/docs/.

[17] SPIFFE, "SPIFFE Standards," Cloud Native Computing Foundation project, accessed 15 August 2026, https://spiffe.io/docs/latest/spiffe-about/spiffe-concepts/.

[18] Linux Kernel Documentation, "Seccomp BPF (Secure Computing with Filters)," accessed 15 August 2026, https://www.kernel.org/doc/html/latest/userspace-api/seccomp_filter.html.

[19] T. Heo, "Control Group v2," Linux Kernel Documentation, 2015-2026.

[20] W3C, "PROV-O: The PROV Ontology," W3C Recommendation, 2013.

[21] L. Torres-Arias et al., "in-toto: Providing farm-to-table guarantees for bits and bytes," USENIX Security Symposium, 2019.

[22] OpenSSF, "Supply-chain Levels for Software Artifacts (SLSA)," specification, accessed 15 August 2026, https://slsa.dev/spec/.

[23] A. Verma et al., "Large-scale cluster management at Google with Borg," EuroSys, 2015.

[24] K. J. Astrom and R. M. Murray, Feedback Systems: An Introduction for Scientists and Engineers, Princeton University Press, 2008.

[25] S. Gilbert and N. Lynch, "Brewer's conjecture and the feasibility of consistent, available, partition-tolerant web services," SIGACT News, 2002.

[26] NIST, "Zero Trust Architecture," NIST SP 800-207, 2020.

[27] Cloud Native Computing Foundation, "CloudEvents Specification," accessed 15 August 2026, https://cloudevents.io/.

[28] D. Hardt, "The OAuth 2.0 Authorization Framework," RFC 6749, 2012.

[29] OpenID Foundation, "OpenID Connect Core 1.0," 2014.

[30] ISO/IEC 42001:2023, Information technology - Artificial intelligence - Management system.

[31] ISO/IEC 23894:2023, Information technology - Artificial intelligence - Guidance on risk management.

[32] B. Beyer et al., Site Reliability Engineering: How Google Runs Production Systems, O'Reilly Media, 2016.

[33] L. Lamport, Specifying Systems: The TLA+ Language and Tools for Hardware and Software Engineers, Addison-Wesley, 2002.

[34] NIST, "Security and Privacy Controls for Information Systems and Organizations," NIST SP 800-53 Rev. 5, 2020.

[35] W3C OWL Working Group, "OWL 2 Web Ontology Language Document Overview (Second Edition)," W3C Recommendation, 11 December 2012, https://www.w3.org/TR/owl2-overview/.

[36] W3C Data Shapes Working Group, "Shapes Constraint Language (SHACL)," W3C Recommendation, 20 July 2017, https://www.w3.org/TR/shacl/.

[37] ISO/IEC 21838-2:2021, Information technology - Top-level ontologies (TLO) - Part 2: Basic Formal Ontology (BFO), 2021.

[38] H. Elbakoury, "TempoTrace v2: Accurate Distributed Tracing for Large-Scale AI Infrastructure: Time Synchronization as a Foundation for Reliable Observability," technical white paper, unpublished manuscript, 2026.

[39] NIST, "Guide to Attribute Based Access Control (ABAC) Definition and Considerations," NIST SP 800-162, 2014, updated 2019.

[40] T. Lodderstedt, J. Richer, and B. Campbell, "OAuth 2.0 Rich Authorization Requests," RFC 9396, 2023.

[41] R. Hedberg et al., "OpenID Federation 1.0," OpenID Foundation, Final, 17 February 2026.

[42] M. Jones et al., "OAuth 2.0 Token Exchange," RFC 8693, 2020.